\documentclass[longauth]{aa} 

\usepackage{graphicx}

\usepackage{txfonts}

\usepackage{hyperref} 
\hypersetup{colorlinks=true,linkcolor=blue,citecolor=blue,urlcolor=blue}
\usepackage{pdflscape}
\usepackage{graphicx}
\usepackage{lineno}

\usepackage{colortbl}
\usepackage{listings}
\newcommand{\gaia}{\textit{Gaia}}
\newcommand{\teff}{$T_{\rm eff}$}
\newcommand{\logg}{$\log g$}
\newcommand{\met}{$\rm [M/H]$}
\newcommand{\alphafe}{$\rm [\alpha/Fe]$}

\newcommand{\vbroad}{$\rm v_{broad}$}

\newcommand{\Vrad}{$V_{\rm Rad}$}

\newcommand{\Vsini}{{\it V$\sin{\rm i}$}}
\newcommand{\gspspec}{GSP-Spec}

\newcommand{\numax}{$\nu_{\mathrm{max}}$}

\newcommand{\kepler}{\textit{Kepler}}

\newcommand{\textnothing}[1]{{#1}} 

\newcommand{\orcidlink}[1]{\protect\href{https://orcid.org/#1}{\protect\includegraphics[width=8pt]{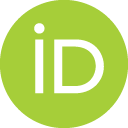}}}

\begin{document}

   \title{\textit{Gaia} Data Release 4: The General Stellar Parametriser from Spectroscopy (GSP-Spec)}

\author{P.A. Palicio\inst{1,2,3}\orcidlink{0000-0002-7432-8709} \and
    A. Recio-Blanco\inst{1}\and
    P. de Laverny\inst{1}\and
    C. Navarrete\inst{1,4}\orcidlink{0000-0002-4777-9934}\and
    C. Ordenovic \inst{1}\and
    N. Nardetto \inst{1}\and
    N. Cristi-Cambiaso\inst{1,5}\orcidlink{0009-0005-2053-1671} \and
    D. Stello\inst{6,7}\orcidlink{0000-0002-4879-3519}\and
    M. Hon\inst{8}\and
    J. Bland-Hawthorn\inst{7} \and
    Sz.~M{\'e}sz{\'a}ros \inst{9,10} \and 
    M.A. Álvarez \inst{11,12} \and 
    T. Tepper-García \inst{7}\and
    M. Manteiga \inst{11,12} \and
    C. Dafonte \inst{11,12} \and 
    Y. Fremat\inst{13}  \and
    G. Seabroke\inst{14} \and
    M. Smith\inst{14} \and
    D. Katz\inst{15}\orcidlink{0000-0001-7986-3164} \and
    F. Pailler \inst{16} \and 
    O. Creevey \inst{1} \and
    E. Spitoni\inst{17}\orcidlink{0000-0001-9715-5727}\and
    C. Soubiran \inst{18}\orcidlink{0000-0003-3304-8134} \and 
    A. Abreu Aramburu\inst{19}\orcidlink{0000-0003-3959-0856} \and
    R. Andrae\inst{20,21}\orcidlink{0000-0001-8006-6365} \and
    S. Baig\inst{22}\orcidlink{0009-0004-8992-680X} \and
    C.A.L. Bailer-Jones\inst{20} \and
    J. Bakker\inst{23} \and
    A.  Barbier\inst{16}\orcidlink{0009-0004-0983-931X} \and
    N. Baudeau\inst{24}\orcidlink{0009-0002-9116-3296} \and
    I. Bellas-Velidis\inst{25} \and
    N. Brouillet\inst{18}\orcidlink{0000-0002-3274-7024} \and
    R. Carballo\inst{26}\orcidlink{0000-0001-7412-2498} \and
    L. Casamiquela\inst{27}\orcidlink{0000-0001-5238-8674} \and
    A. Chiavassa\inst{1}\orcidlink{0000-0003-3891-7554} \and
    W.J. Cooper\inst{22,28}\orcidlink{0000-0003-3501-8967} \and
    L. Delchambre\inst{29}\orcidlink{0000-0003-2559-408X} \and
    T.E. Dharmawardena\inst{20,30,31}\orcidlink{0000-0002-9583-5216} \and
    F. Di Giacomo\inst{32}\orcidlink{0000-0002-9180-1019} \and
    M. Dirk\inst{33,28}\orcidlink{0009-0000-5181-7924} \and
    R. Drimmel\inst{28}\orcidlink{0000-0002-1777-5502} \and
    M. Fouesneau\inst{20}\orcidlink{0000-0001-9256-5516} \and
    D. Garabato\inst{11,12}\orcidlink{0000-0002-7133-6623} \and
    P. Garc\'{i}a-Lario\inst{23}\orcidlink{0000-0003-4039-8212} \and
    A. Gomez\inst{11}\orcidlink{0000-0002-3796-3690} \and
    B. Grieger\inst{34}\orcidlink{0000-0002-9420-4295} \and
    D. Hatzidimitriou\inst{35}\orcidlink{0000-0002-5415-0464} \and
    U. Heiter\inst{36}\orcidlink{0000-0001-6825-1066} \and
    S. Jamal\inst{20}\orcidlink{0000-0002-3929-6668} \and
    G. Kordopatis\inst{1}\orcidlink{0000-0002-9035-3920} \and
    A.J. Korn\inst{36}\orcidlink{0000-0002-3881-6756} \and
    A.C. Lanzafame\inst{37,38}\orcidlink{0000-0002-2697-3607} \and
    Y. Lebreton\inst{27,39}\orcidlink{0000-0002-4834-2144} \and
    A. Lobel\inst{13}\orcidlink{0000-0001-5030-019X} \and
    A. Lorca\inst{34}\orcidlink{0000-0002-7985-250X} \and
    C.P. Marcellino\inst{37}\orcidlink{0009-0004-1508-1218} \and
    D.J. Marshall\inst{40}\orcidlink{0000-0003-3956-3524} \and
    I. Oreshina-Slezak\inst{1} \and
    L. Pallas-Quintela\inst{11,12}\orcidlink{0000-0001-9296-3100} \and
    X. P\'{e}rez-Couto\inst{11,12}\orcidlink{0000-0001-5797-252X} \and
    E. Poggio\inst{28}\orcidlink{0000-0003-3793-8505} \and
    C. Robin\inst{41} \and
    R. Santove\~{n}a\inst{11,12}\orcidlink{0000-0002-9257-2131} \and
    L.M. Sarro\inst{42}\orcidlink{0000-0002-5622-5191} \and
    M. Schultheis\inst{1}\orcidlink{0000-0002-6590-1657} \and
    A. Silvelo\inst{12}\orcidlink{0000-0002-5126-6365} \and
    R.L. Smart\inst{28,22}\orcidlink{0000-0002-4424-4766} \and
    R. Sordo\inst{32}\orcidlink{0000-0003-4979-0659} \and
    F. Th\'{e}venin\inst{1}\orcidlink{0000-0002-5032-2476} \and
    G. Torralba Elipe\inst{11,43,12}\orcidlink{0000-0001-8738-194X} \and
    E. Trentin\inst{44}\orcidlink{0000-0002-3899-566X} \and
    A. Ulla\inst{45,46}\orcidlink{0000-0001-6424-5005} \and
    E. Utrilla\inst{47} \and
    A. Vallenari\inst{32}\orcidlink{0000-0003-0014-519X} \and
    H. Zhao\inst{48}\orcidlink{0000-0003-2645-6869} \and
    J. Zorec\inst{49}\orcidlink{0000-0003-1257-6915}
    }
    \authorrunning{Palicio et al.} \institute{     
\inst{1}\textit{Universit\'e C\^ote d'Azur, Observatoire de la C\^ote d'Azur, CNRS, Laboratoire Lagrange, Bd de l'Observatoire, CS 34229, 06304 Nice cedex 4, France\\
    \inst{2}\textit{Instituto de Astrof\'isica de Canarias, E-38205 La Laguna, Tenerife, Spain}\\
    \inst{3}\textit{Universidad de La Laguna, Dpto. Astrof\'isica, E-38206 La Laguna, Tenerife, Spain}\\
    \email{palonso@iac.es}\\
               }
    \inst{4}{\textit{Departamento de Física, Universidad Técnica Federico Santa María, Vicuña Mackenna 3939, San Joaquín, Santiago, Chile}}\\
    \inst{5}{\textit{Centre d'Etudes et de Recherche de Grasse (CERGA), ACRI-ST, Avenue Nicolas Copernic, Grasse, 06130, Provence-Alpes-Côte-d'Azur, France}}\\
    \inst{6}\textit{School of Physics, University of New South Wales, Sydney, NSW 2052, Australia}\\
    \inst{7}\textit{Sydney Institute for Astronomy, School of Physics, University of Sydney, NSW 2006, Australia}\\
    \inst{8}\textit{Department of Physics, National University of Singapore, 21 Lower Kent Ridge Road, 119077 Singapore}\\  
    \inst{9}\textit{HUN-REN CSFK, Konkoly Observatory, Konkoly Thege Mikl\'os \'ut 15-17, Budapest, 1121, Hungary}\\
    \inst{10}\textit{ELTE E\"otv\"os Lor\'and University, Gothard Astrophysical Observatory, 9700 Szombathely, Szent Imre H. st. 112, Hungary} \\
    \inst{11}\textit{Universidade da Coru\~{n}a (UDC), Department of Computer Science and Information Technologies, Campus de Elvi\~na s/n, 15071 A Coru\~na, Galicia, Spain}\\
    \inst{12}\textit{CIGUS CITIC, Centre for Information and Communications Technologies Research, Universidade da Coru\~na, Campus de Elvi\~na s/n, 15071 A Coru\~na, Galicia, Spain}\\ 
    \inst{13}\textit{Royal Observatory of Belgium, Ringlaan 3, 1180, Brussels, Belgium}\\
    \inst{14}\textit{Mullard Space Science Laboratory, University College London, Holmbury St Mary, Dorking, Surrey, RH5 6NT, UK}\\
    \inst{15}\textit{LIRA, Observatoire de Paris, Universit\'e PSL, Sorbonne Universit\'e, Universit\'e Paris Cit\'e, CY Cergy Paris Universit\'e, CNRS, 92190 Meudon, France}\\
    \inst{16}\textit{CNES Centre Spatial de Toulouse, 18 avenue Edouard Belin, 31401 Toulouse Cedex 9, France} \\
    \inst{17}\textit{I.N.A.F. Osservatorio Astronomico di Trieste, via G.B. Tiepolo 11, 34131, Trieste, Italy }\\
    \inst{18}\textit{Laboratoire d'astrophysique de Bordeaux, Univ. Bordeaux, CNRS, B18N, allée Geoffroy Saint-Hilaire, 33615 Pessac, France}\\
    \inst{19}{\textit{Universidad Complutense de Madrid, Av. Complutense, s/n, Moncloa - Aravaca, 28040 Madrid, Spain}}\\
    \inst{20}{\textit{Max Planck Institute for Astronomy, K\"{o}nigstuhl 17, 69117 Heidelberg, Germany}}\\
    \inst{21}{\textit{Deutsches Zentrum f\"{u}r Astrophysik, Postplatz 1, 02826 G\"{o}rlitz, Germany}}\\
    \inst{22}{\textit{Centre for Astrophysics Research, University of Hertfordshire, College Lane, AL10 9AB, Hatfield, United Kingdom}}\\
    \inst{23}{\textit{European Space Agency (ESA), European Space Astronomy Centre (ESAC), Camino bajo del Castillo, s/n, 28692 Villanueva de la Ca\~{n}ada, 28692 Madrid, Spain}}\\
    \inst{24}{\textit{Telespazio for CNES Centre Spatial de Toulouse, 18 avenue Edouard Belin, 31401 Toulouse Cedex 9, France}}\\
    \inst{25}{\textit{National Observatory of Athens, I. Metaxa and Vas. Pavlou, Palaia Penteli, 15236 Athens, Greece}}\\
    \inst{26}{\textit{Dpto. de Matem\'{a}tica Aplicada y Ciencias de la Computaci\'{o}n, Univ. de Cantabria, ETS Ingenieros de Caminos, Canales y Puertos, Avda. de los Castros s/n, 39005 Santander, Spain}}\\
    \inst{27}{\textit{LIRA, Observatoire de Paris, Universit\'{e} PSL, Sorbonne Universit\'{e}, Universit\'{e} Paris Cit\'{e}, CY Cergy Paris Universit\'{e}, CNRS, 5 Place Jules Janssen, 92190 Meudon, France}}\\
    \inst{28}{\textit{INAF - Osservatorio Astrofisico di Torino, via Osservatorio 20, 10025 Pino Torinese (TO), Italy}}\\
    \inst{29}{\textit{Institut d'Astrophysique et de G\'{e}ophysique, Universit\'{e} de Li\`{e}ge, 19c, All\'{e}e du 6 Ao\^{u}t, B-4000 Li\`{e}ge, Belgium}}\\
    \inst{30}{\textit{Center for Computational Astrophysics, Flatiron Institute, 162 Fifth Ave, New York, NY 10010, USA}}\\
    \inst{31}{\textit{Monash University, 10 College Walk, Monash University, Clayton, VIC 3800, Australia}}\\
    \inst{32}{\textit{INAF - Osservatorio astronomico di Padova, Vicolo Osservatorio 5, 35122 Padova, Italy}}\\
    \inst{33}{\textit{University of Hertfordshire}}\\
    \inst{34}{\textit{Aurora Technology for European Space Agency (ESA), European Space Astronomy Centre (ESAC), Camino bajo del Castillo, s/n, 28692 Villanueva de la Ca\~{n}ada, 28692 Madrid, Spain}}\\
    \inst{35}{\textit{Department of Physics, Section of Astrophysics, Astronomy and Mechanics, National and Kapodistrian University of Athens, University Campus Zografos, GR 15784, Athens, Greece}}\\
    \inst{36}{\textit{Observational Astrophysics, Division of Astronomy and Space Physics, Department of Physics and Astronomy, Uppsala University, Box 524, 751 20 Uppsala, Sweden}}\\
    \inst{37}{\textit{INAF - Osservatorio Astrofisico di Catania, via S. Sofia 78, 95123 Catania, Italy}}\\
    \inst{38}{\textit{Dipartimento di Fisica e Astronomia "Ettore Majorana", Universit\`{a} di Catania, Via S. Sofia 64, 95123 Catania, Italy }}\\
    \inst{39}{\textit{Universit\'{e} Rennes, CNRS, IPR (Institut de Physique de Rennes) - UMR 6251, 35000 Rennes, France}}\\
    \inst{40}{\textit{Institut de Recherche en Astrophysique et Plan\'{e}tologie (IRAP), CNRS, CNES, Universit\'{e} de Toulouse, France}}\\
    \inst{41}{\textit{Thales Services for CNES Centre Spatial de Toulouse, 18 avenue Edouard Belin, 31401 Toulouse Cedex 9, France}}\\
    \inst{42}{\textit{Dpto. de Inteligencia Artificial, UNED, c/ Juan del Rosal 16, 28040 Madrid, Spain}}\\
    \inst{43}{\textit{Escuela Superior de Ingenier\'{i}a y Tecnolog\'{i}a - Universidad Internacional de la Rioja, Spain}}\\
    \inst{44}{\textit{INAF - Osservatorio Astronomico di Capodimonte, Via Moiariello 16, 80131, Napoli, Italy}}\\
    \inst{45}{\textit{Applied Physics Department, Universidade de Vigo, 36310 Vigo, Spain}}\\
    \inst{46}{\textit{Centro de Investigaci\~{o}n Mari\~{n}a, Universidade de Vigo, CIM/GEOMA, 36310 Vigo, Galicia, Spain}}\\
    \inst{47}{\textit{Aurora Technology for European Space Agency (ESA), European Space Astronomy Centre (ESAC), Camino bajo del Castillo, s/n, 28692 Villanueva de la Ca\~{n}ada, 28692 Madrid, Spain }}\\
    \inst{48}{\textit{Institute of Astronomy and Physics, Inner Mongolia University, Hohhot 010021, People's Republic of China}}\\
    \inst{49}{\textit{Sorbonne Universit\'{e}, CNRS, UMR7095, Institut d'Astrophysique de Paris, 98bis bd. Arago, 75014 Paris, France}}
}
   \date{Received ; accepted }

  \abstract
   {The chemo-physical stellar parametrisation is fundamental to many astronomical areas, such as exoplanet, stellar, and Galactic physics.}
   {We derive the stellar properties of 35 million stars observed with the \gaia\ Radial Velocity Spectrometer at a resolving power $\sim$11,500, 95\% of which with magnitude $2<G<15.25$~mag.}
   {We used the GSP-Spec module to analyse the combined spectra of these sources, and the epoch spectra of a preselected sample of variable stars. For \gaia\ DR4, GSP-Spec was updated to account for the stellar rotation, to extend the covered effective-temperature range up to late B-type stars, and to determine additional chemical abundances, among other improvements.}
   {We estimated the effective temperatures, surface gravities, global metallicities, and enrichment in $\alpha$-elements with respect to iron abundances for more than 35 million sources, and the abundances of 21 chemical species: N, Na, Mg, Al, Si, P, S, Cl, K, Ca, Ti, Cr, Fe~I, Fe~II, Ni, Sr, Zr, Ce, Nd, Sm, and Hf. This means 8 new elements compared to DR3. The quality of all these determinations can be explored through a set of quality flags that we recommend to adopt for scientific exploitations.}
   {This is the largest catalogue of atmospheric parameters and chemical abundances to date. It exceeds those from ground-based surveys with medium or higher resolution by more than a factor of $\sim$30.
   Dedicated calibrations significantly reduce systematic biases with respect to literature compilations. Mainly due to the increase in spectral signal-to-noise ratio, the overall precision has improved since DR3 for atmospheric parameters and abundances by a factor of $\sim$2 at least, supporting a wide range of scientific applications. \gspspec\ products are publicly available in specific \gaia\ archive tables, and for a specific high-quality sample, through \texttt{gaia\_source}.}

    \maketitle
    \nolinenumbers
%

\section{Introduction}
\par Stellar spectroscopy is one of the most powerful tools in modern astronomy because it enables the characterisation of individual stars, providing information not only about their birth conditions, internal structure, evolution, fundamental parameters \citep{deLavernyMRL26}, and ages \citep{Taniguchi26}, but also about the systems to which they belong or that they host \citep{FreemanBlandHawthorn2002}. For instance, the characterisation of individual sources in the Milky Way and its satellites has revealed multiple stellar populations whose differences in location, age, composition, and kinematics, among other properties, encode information about their origin and subsequent evolution \citep{Hasselquist21, PVP_Chem_Cart, RecioBlanco24, Kushniruk26}. In this context, large ground-based spectroscopic surveys developed over the past two decades, such as the Apache Point Observatory Galactic Evolution Experiment \citep[APOGEE,][]{APOGEEpaper, APOGEE2paper}, the Large Sky Area Multi-Object Fiber Spectroscopic Telescope (LAMOST) survey \citep[][]{Cui2012, LamostReview, Yan2022}, the Galactic Archaeology with HERMES (GALAH) survey \citep[][]{GalahPaper15}, the Radial Velocity Experiment \citep[RAVE,][]{Steinmetz20}, the Dark Energy Spectroscopic Instrument (DESI) survey \citep[][]{Desi16a, Desi16b}, the \textit{Gaia}-ESO survey \citep{Gilmore22, Randich22, Hourihane23}, and Milky Way Mapper \citep{Meszaros25}, together with the \gaia\ space mission \citep{GaiaPaper16}, have significantly advanced our understanding across a wide range of scales from planetary to extragalactic systems. As examples of works based on \gaia\ spectroscopic data, we cite \cite{Yee23, Swastik23, deLavernyExopl} for studies on exoplanets, \citet{Viscasillas23} for star clusters, \citet{Barbillon26, Barbillon25} for the interstellar medium and Galactic arm cartography, and \citet{Monari19, Hunt19} for the effects of the bar on the disc dynamics. Concerning stellar astrophysics, one could find studies on $\gamma$~Dor variables \citep{deLavernyGamma}, red giant binaries \citep{Navarrete2025}, solar twins \citep{Taniguchi26}, and $s$-element abundances in asymptotic giant branch and less evolved stars \citep{Contursi23, Contursi24}, among other examples.
\par Though primarily designed for astrometry, the \gaia\ satellite incorporates the on-board Radial Velocity Spectrograph \citep[RVS;][]{Katz04, Cropper18} that operates  in the wavelength range of the near-infrared Ca\textsc{II} triplet (847--874~nm) with a resolving power $\rm \mathcal{R} \approx 11{,}500$. This instrument enabled the determination of line-of-sight velocities for $\sim 80$~million stars \citep{Katz26}, completing their kinematic information, and the characterisation of a fraction of them that were analysed by the Astrophysical Parameters Inference System module \citep[Apsis;][]{Apsis2013, Creevey26}, developed by the eighth coordination unit of the \gaia\ Data Processing and Analysis Consortium\footnote{DPAC is organised into nine coordination units (CUs), each responsible for specific aspects of data processing \citep{OMullane09}. Those mentioned in this work are CU6 (Spectroscopic Processing), CU7 (Variability Processing), and CU8 (Astrophysical Parameters).} (DPAC-CU8) and ingested in the \gaia\ pipeline. 
\par Among the submodules that form the Apsis pipeline, the General Stellar Parametriser from Spectroscopy \citep[hereafter \gspspec;][]{GSPSpecDR3} is devoted to the determination of the atmospheric parameters (effective temperature \teff, surface gravity \logg, mean metallicity [M/H], and enrichment in $\alpha$-elements versus iron \alphafe) and chemical abundances ([X/H] or [X/Fe]) using RVS spectra alone as input. This contrasts with the General Stellar Parametriser from Photometry \citep[hereafter GSP-Phot;][]{GSPPhotDR3}, another module of Apsis, which combines astrometry, photometry, and low-resolution BP/RP spectra plus constraints from isochrones to parametrise 471 million sources, but only metallicity is provided for the chemical characterisation. Additionally, the results of \gspspec\ are used within Apsis for the operations of the downstream Extended Stellar Parametriser modules ESP-CS, ESP-HS, and ESP-ELS, which are focused on specific cool stars, hot stars, and emission-line stars, respectively. When available, the Final Luminosity Age Mass Estimator \citep[FLAME;][]{FLAME26} considers the atmospheric parameters from \gspspec\ as input instead of those from GSP-Phot.
\par The first results from \gspspec\ were published as part of the third \gaia\ data release \citep[\gaia\ DR3;][]{GaiaDR3paper} and comprised the analysis of more than 5.6 million sources, whose spectra were collected during the first 34 months of observations. In this work, we present the updates implemented in the \gspspec\ module, together with the new results obtained from the analysis of \gaia\ DR4 spectra, collected over the 66 months of observations that constitute the nominal mission lifetime \citep{DR4-DPACP-297}. This paper therefore constitutes the reference for \gspspec\ products until \gaia\ DR5, which is expected no earlier than 2030, which will comprise the 10~yr of the nominal plus extended mission. 
\par This paper is organised as follows. In Sect. \ref{Sect_2_pipeline} we describe the improvements in the \gspspec\ pipeline. Section \ref{Sect_postpro} addresses the \gspspec\ post-processing. Section \ref{Sect_GSP_Spec_results} illustrates the resulting products of \gspspec\ obtained from the analysis of combined and single-transit spectra. The recommended quality indicators and filters are explained in Sect. \ref{Sect_flags}. Final conclusions and remarks can be found in Sect. \ref{Sect_conclusions}. Examples of scientific validation are shown in Appendix \ref{Sect_ChemicalCartography}. The comparison with external catalogues is shown in Appendix \ref{App_LitVal}. Complementary material and technical information can be found in the subsequent appendices, the technical notes \citet{Palicio26LSF, Palicio26Calib}, and the online documentation for \gaia\ DR4 \citep{OnlineDocDR4}.
%
\section{The DR4 \gspspec\ pipeline}
\label{Sect_2_pipeline}
\par The \gspspec\ module implements a sequence of algorithms to parametrise the \gaia\ sources from their RVS information. Since the core of the current version of \gspspec\ is very similar to that detailed in \citet{GSPSpecDR3} for \gaia\ DR3 \citep[see their Sect.~6 and Fig.~4, together with the description of the DEGAS, MATISSE, and GAUGUIN algorithms in][]{Bijaoui10, MATISSE, Bijaoui12, RecioBlanco16}, we focus exclusively on its updates for DR4. 
\subsection{Main improvements in \gspspec\ for DR4}
\label{Sect_MainImpro}
\par In contrast to \gaia\ DR3, in which only RVS stacked\footnote{We refer to ``combined'' or ``stacked'' spectra, in contrast to their ``epoch'' or ``single transit'' counterparts, as those obtained by co-adding the spectral fluxes from multiple individual observations, once corrected from Doppler-shift.} spectra with signal-to-noise ratio (S/N) above 20 were considered, in DR4 we analysed any stacked spectra with an S/N ratio higher than 5. More precisely, these were 22{,}127{,}848 spectra with $\rm 5<S/N<15$, and 13{,}322{,}505 with S/N $\geq 15$. The resulting selection yielded a sample in which 95\% of the sources have magnitudes $2<G<15.25$~mag, with a median radial velocity uncertainty at the faint limit of $2.4\pm1.0$~km~s$^{-1}$.
\par Furthermore, almost 188,000 epoch spectra of a preselected sample of $\sim8,475$ Cepheids and RR Lyrae variable stars  were also parametrised in a similar way as the stacked spectra, but were corrected for an additional Doppler shift using the epoch CU6 line-of-sight velocities as reference \citep{Blomme26}. These sources were selected based on their variability, as reported by CU7 for \gaia\ DR3 \citep{Ripepi23, Clementini23}. Additionally, no constraint on the minimum S/N was imposed on transit spectra for their analysis. However, sources with line-broadening parameter \vbroad\ > 20 km s$\rm ^{-1}$, as reported by CU6, were excluded.
\par Moreover, we recall that the estimation of the four atmospheric parameters is used to improve the continuum normalisation of the observed spectrum, which is then reintroduced into the pipeline to repeat the entire workflow. Unlike for \gaia\ DR3 operations, where only a fixed number of repetitions was set, we imposed the convergence criteria ${\rm \Delta} T_{\rm eff}\ {\rm < 20}$~K, $\rm \Delta \log{\it g} < 0.01$~dex, $\rm \Delta [M/H] < 0.05$~dex, and $\rm \Delta [\alpha/Fe] < 0.1$~dex for DR4, limiting the maximum number of iterations to 50. Similarly, we improved the error estimation by increasing the number of random realisations of the observed spectra from 50 to 100.
\par Another important improvement was the extension of the parametrisation to stars much hotter than in DR3. For this purpose, we extended the reference grids to \teff=14,000~K (see Sect.~\ref{Sect_grids}). This also allowed us to more precisely characterise stars with \teff>7,000~K in DR3 that might be affected by reference grid border effects. Conversely, at \teff~$\lesssim 4{,}000$~K, absorption by TiO molecules can become strong in oxygen-rich stars and can introduce degeneracies between the parameters \citep[see e.g.][but also Fig. 1 in \citealt{Contursi21}]{deLaverny2012}. This is a challenge for the stellar parametrisation \citep[see e.g.][]{Rich2005, Uttenthaler2015}.
Furthermore, the absorption caused by these molecules decreases the flux across the spectrum, producing a pseudo-continuum at any wavelength that can be much lower than unity. The identification of such a pseudo-continuum is highly degenerate with the estimation of the stellar chemo-physical parameters and makes the convergence to the correct solution and the proper normalisation challenging. A detailed analysis of \gaia~DR3 cool-M giants is presented in Cristi-Cambiaso et al. (in prep.), with an updated pipeline (not used in DR4) designed specifically for cool giants.
\par The parametrisation of stars with \vbroad\ velocities (that include the rotational velocities, \Vsini) derived by the DPAC/CU6 module \citep{Sartoretti26} and with an S/N$>$15 was also specifically addressed. Practically, we considered the seven broadening velocity domains reported in Table \ref{tab_vbroad_intervals}, whose implementation depends on the spectral S/N and broadening values. Low S/N ($<$15) combined spectra were parametrised using the A grid, as done in \citet{GSPSpecDR3} for the full \gaia\ DR3 \gspspec\ sample. In contrast, higher S/N combined spectra were analysed with grids B-G, depending on their \vbroad. For sources without a broadening determination, \gspspec/DR4 used grid B. Epoch spectra were analysed with grids B-D since almost no variable sources ($\sim4\%$) in the input catalogue have higher broadening values. 
\par As a complementary and independent approach for DR4, an artificial neural network (ANN) method was also tested \citep[for the details, see Sect. 16.3.4.5 in][]{OnlineDocDR4}. These ANN parameters can be found in an auxiliary tables, and we recommend that future users preferentially adopt the parameters of the main table (see Appendix~\ref{Sect_App_ANN} for a description of the ANN-derived parameters). This ANN method adopts a data-driven approach based on observed RVS spectra. The training set, consisting of spectra sampled over 962 wavelength points ($wlp$), was built by cross-matching \gaia\ DR3 sources with APOGEE DR17 and GALAH DR3 \citep{GALAHDR3}. We retained stars with uncertainties lower than 200~K in \teff, 0.2 in \logg, and 0.1 dex in \met\ and \alphafe, and RVS spectra with S/N$>$50. The resulting sample comprises 64,305 spectra, approximately 82\% from the \gaia--APOGEE cross-match and 18\% from \gaia--GALAH. By relying on observed spectra, this approach reduces the ANN dependence on synthetic grids and enables the model to naturally account for the noise characteristics and observational effects present in RVS spectra. No post-processing calibration was applied to ANN parameters.
\par Finally, the DR4 \gspspec\ operations were performed at the Data Processing Centre C (DPCC) facilities \citep{Chaoul11}, hosted by the Centre National d'Études Spatiales, as in DR3. In total, these operations required 160.2 years of CPU time to analyse 35{,}450{,}353 sources, plus 7.3 CPU-years for the epoch spectra. An additional 4.9 CPU-years were spent on post-processing.
\subsection{DR4 reference grids of synthetic spectra}
\label{Sect_grids}
\par As previously mentioned, the \gspspec\ stellar parametrisation relies on a set of synthetic spectra, defined by a unique combination of (\teff, \logg, \met, \alphafe). It is referred to as the 4D grid, which contains 77,141 spectra with ${\rm 2{,}600\le} T_{\rm eff}{\rm \le14{,}000}$~K. All these spectra were convolved with a classical rotational profile for the values reported in the second column of Table \ref{tab_vbroad_intervals}.
\par The DR4 FGKM-type high-resolution (HR) spectra ($T_{\rm eff} {\rm \leq 8{,}000~K}$) were computed as for DR3, adopting the solar abundance from \citet{Grevesse07}. We refer to Sect.~4 of \cite{GSPSpecDR3} for a detailed description of their computation. The only DR4 changes for the calculation are that
(i) the line list of \citet{Contursi21} was updated by adding new molecular line lists from the following species: NaH \citep{NaH}, CrH \citep{CrH}, PO \citep{PO_PS}, TiH \citep{TiH}, CaO \citep{CaO}, HCN \citep{HCN}, HCl (HITRAN), H$_2$O \citep{H2O}, and C$_2$ \citep{C2}, and (ii) atomic line Stark broadening with data retrieved from VALD \citep{VALD} were considered together with the V19.1.5 version of Turbospectrum \citep{Plez12}.
\par In addition, we considered spectra of hotter stars ($ T_{\rm eff}{\rm>8{,}000}$~K) that were computed for the CU6 analysis \citep[see][for details]{DR4-DPACP-192}. Since this grid does not include variations in \alphafe, we fixed the \alphafe-values of its spectra to include it into our 4D grid by following the classical relation observed for Galactic populations \citep{McWilliam97}: \alphafe = 0.0~dex for [M/H] $\ge$ 0.0~dex, \alphafe = +0.4~dex for [M/H] $\le$ $-$1.0~dex, and \alphafe = $-$0.4 $\times$ [M/H] for $-$1.0 $\le$ [M/H] $\le$ 0.0~dex. 
We also realised by comparing the normalised fluxes of the cool and hot star grids at \teff\ = $8{,}000$~K (all the other parameters were kept constant) that their normalisation slightly differed (this might result from the different codes adopted in their calculation). 
We therefore forced the hot star spectra to match the continuum level at \teff\ = $8{,}000$~K by renormalising them, adopting linear relations whose slopes were defined through the spectra in common for each \logg\ and \met\ values.
\par 
Finally, and as in DR3, we computed 5D grids to derive individual chemical abundances, $\rm [X/Fe]$.
These HR grids contain $\sim$575{,}000 spectra for most of the elements and up to $\sim$750{,}800 for Ca, Ti, and Fe, since their lines can be detected at lower metallicities.
No rotational broadening was considered for these 5D grids. We therefore recommend using the derived abundances with care for stars with high \vbroad\ values.
\par To fit the observed spectra, the HR synthetic grid described above must be convolved with the instrumental line spread function (LSF) to match the RVS spectral resolution. For \gaia\ DR3, this convolution was performed using a Gaussian LSF with an effective resolving power of $\mathcal{R} \sim 11{,}500$. However, the tests with epoch spectra performed by \citet{Palicio26LSF} revealed that the updated LSF from CU6\footnote{See \url{https://www.cosmos.esa.int/web/gaia/dr4-radial-velocity-spectrometer-line-spread-functions} and references therein.} must be adopted to reduce the systematic differences between the two fields of view (FoVs), as illustrated in Fig.~\ref{Fig_FOV_dependence}. Similarly, the exclusion of the Ca\,\textsc{ii} triplet cores from the \gspspec\ analysis constitutes one of the major changes with respect to DR3 because as \citet{Palicio26LSF} concluded, it improves the agreement with the literature for \teff, \logg, and \met\, while affecting \alphafe\ only marginally.
\subsection{Individual chemical abundances}
\label{Sect_abundances}
\par One of the other changes on \gspspec\ operations for \gaia\ DR4 concerns the chemical abundances. The selected lines for the chemical abundance derivation are summarised in Table~\ref{tab_line_list}, which constitutes an updated version of the table used in \citet{GSPSpecDR3} for \gaia\ DR3 \citep{Contursi21}, where some atomic parameters were revised and lines from new elements were included (G. Contursi, private comm.). In particular, our reanalysis of the synthetic spectra allowed us to identify weak lines in the RVS wavelength domain that provide chemical information when the spectrum quality is sufficiently high. As a result, we extended the original list of 12 elements considered in \gaia\ DR3 (N, Mg, Si, S, Ca, Ti, Cr, Fe, Ni, Zr, Ce, and Nd) with 8 new species (Al, Cl, Hf, K, Na, P, Sm, and Sr). Together with ionised iron (Fe\,\textsc{ii}), this gives a total of 21 abundances to be determined.
\par The \textsc{GAUGUIN} algorithm in the \gspspec\ pipeline does not estimate all elemental abundances at all S/N levels. Instead, it applies element-dependent minimum S/N thresholds based on our experience with DR3, as summarised in Table~\ref{tab_abund_snrmin}. Furthermore, no abundance estimation is performed for stars hotter than $8{,}000$~K because this \teff\ range is not included in the 5D grids. As explained in Sect. 6.8 of \citet{GSPSpecDR3}, for elements with multiple selected lines, we statistically combined their associated abundance estimates into a single value.
\par
\begin{figure}
    \centering
    \includegraphics[width=0.99\linewidth]{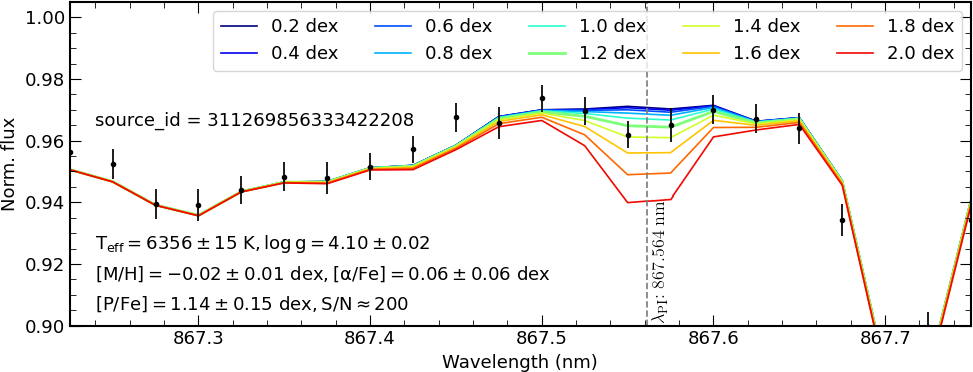}
    \caption{P line for the star with \texttt{source\_id} 311269856333422208. The solid lines correspond to the synthetic spectra computed for different [P/Fe] ratios at the specified parameters, and the observed flux is represented by black dots.}
    \label{fig_PhosphorusLine}
\end{figure}

 Figure \ref{fig_PhosphorusLine} shows an example of the spectral fit of a P line. Like most of the newly added elements, it exhibits a weak line in the RVS wavelength range. Reliable abundance determinations are therefore only possible for spectra with high S/N and sufficiently enhanced abundances, adopting the recommended quality flags (see Sect.~\ref{Sect_flags}).
\section{GSP-Spec post-processing}
\label{Sect_postpro}
\subsection{Polynomial correction of the atmospheric parameters}
\par The accuracy of the atmospheric parameters derived by \gspspec\ is quantified by comparing them with values reported in the literature. For this purpose, we compiled a compendium of 39 catalogues that comprises 907,158 stars in common with \gspspec, the vast majority of which correspond to APOGEE DR17 \citep{APOGEEDR17} and GALAH DR4 \citep{GALAHDR4} targets. This compilation provides spectroscopic determinations of the main atmospheric parameters, together with reference values for the individual abundances of 20 of the 21 chemical species analysed by \gspspec. However, no literature values for [Cl/Fe] were found. The full list of reference catalogues is detailed in Appendix A of \citet{Palicio26Calib}.
\par In contrast to \gaia\ DR3, where the biases in \gspspec\ products mainly varied with \logg, we found an additional non-negligible dependence on the effective temperature that should be corrected. Thus, we extended the single-parameter polynomial calibration proposed by \citet{GSPSpecDR3} by introducing a dependence on $\mathrm{t}=T_{\mathrm{eff}}/5750\,\mathrm{K}$, which gives
\begin{equation}
\label{Eq_2D_fit}
\Delta X = \sum_{n=0}^{5} \sum_{m=0}^{5} C_{n,m}\, t^{n}\, (\log g)^{m},
\end{equation}
where the coefficients $C_{n,m}$ were obtained by performing least-squares fits to the offsets in the parameter $X$ with respect to the literature values. For the particular case of \met\ and \alphafe, different $C_{n,m}$ values are used for each interval of \vbroad\ listed in Table \ref{tab_vbroad_intervals}, while the calibrations of the individual chemical abundances do not incorporate terms in \logg\ (i.e. $C_{n,m}=0$ for $m>0$) because their offsets are adequately described as a function of \teff\ alone. For more details on the analysis of the biases in the \gspspec\ products and the technical aspects of the polynomial calibration, we refer to \citet{Palicio26Calib}.
\par Although the application of Eq.~\ref{Eq_2D_fit} to \teff\ and \logg\ led to a cleaner Kiel diagram, we found that the calibration of the latter could be more refined by incorporating astrometric and photometric information in its post-processing. Furthermore, the polynomial calibration of \logg\ produced a too narrow lower main sequence, while a residual bias was observed in the metal-poor regime of the sub-giant branch and the red giant branch. Therefore, we adopted two complementary methods for the calibration of \logg\,, that is, the astrometric and asteroseismic approaches we describe in the following subsections. For each \gspspec\ star, the calibration method we adopted is indicated by the specific flag \texttt{loggCalibFlag} (see Sect.~\ref{Sect_Flags_Paramflags}), while the calibrated \logg\ can be found in the \gaia\ archive under the name \textsc{logg\_gspspec\_calib}, as derived from the raw value (\textsc{logg\_gspspec}).
\subsection{Astrometric surface gravities}
\label{Sect_astrometric}
\par We overcame the limitation of \gspspec\ in determining \logg\ for cool dwarfs by combining parallax information and photometry with the other \gspspec\ parameters, following the method of \citet[][]{deLavernyMRL26}. Within this approach, the spectroscopically determined \logg\ is used solely as a seed for a refinement of the bolometric corrections, the inversion of the \teff–colour relation, and the conversion factor between the colour excess $E({B_P{-}R_P})$ and $G$-band extinction.

\par The main update with respect to \citet[][]{deLavernyMRL26} concerns the estimation of the distances, for which we made use of the Bayesian framework proposed by \citet{BailerJonesDR2} for \gaia\ DR2 data in order to extend the applicability of our method to fainter and more distant sources. Specifically, we considered the mode of the posterior distribution computed from \gaia\ DR4 corrected parallaxes \citep{Lindegren26} and the prior of \citet{BailerJonesDR2} as the distance estimator. We did not adopt the more sophisticated Bayesian approaches developed in subsequent works by \citet{BailerJoneseDR3} and \citet{BailerJonesDR3} for eDR3 and DR3 data, respectively, in order to balance computational cost and accuracy.
\par
\begin{figure}
    \centering
    \includegraphics[width=0.95\linewidth]{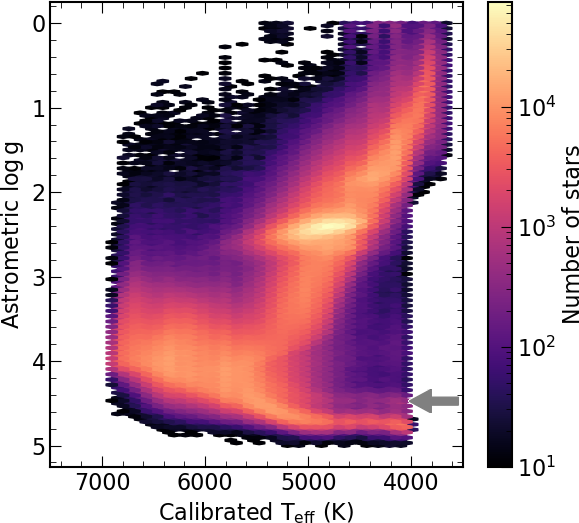}
    \caption{Distribution of sources in the Kiel diagram using the astrometric calibration for \logg. The grey arrow indicates the end of a sequence parallel to the main sequence (MS) that might correspond to similar-mass binaries (see text). The total number of represented stars is 8,935,506. }
    \label{fig_density_atm_param_astromlogg}
\end{figure}

 Figure \ref{fig_density_atm_param_astromlogg} shows the Kiel diagram obtained using astrometric determinations of \logg\ for stars with $\rm S/N>15$ and non-null $\log \chi^2$, from which we excluded stars with \teff\ hotter than $7{,}000$~K. Although initially proposed for dwarfs, the use of astrometric \logg\ values results in a better-defined Kiel diagram beyond the dwarfs than that in the left panel of Fig. 3 in \citet{Palicio26Calib}. In particular, the red clump regime at $\log g \approx 2.5$ and a more continuous transition from cool dwarfs to red giants through the turn-off regime are easily identified. For $T_{\rm eff}\lesssim 4{,}500$~K, weak vertical artefacts are observed due to the normalization issues described in Sect. \ref{Sect_MainImpro}.
\par A secondary lower main sequence lies at cool temperatures (indicated by a grey arrow in Fig. \ref{fig_density_atm_param_astromlogg}) that is offset by $\approx -0.3$~dex with respect to the dominant one. This tentatively corresponds to the sequence populated by binary systems with companions of similar mass, analogous to that found by \citet{Babusiaux18} in the \gaia\ DR2 Hertzsprung--Russell diagram \citep[HRD, see ][]{GaiaDR2paper}. Our offset $\Delta \log g = -0.3$~dex agrees with the theoretical expectation for a doubling of the absolute luminosity, ($\Delta \log g = -\log_{10}2$), which translates into the $\sim$0.753~mag shift observed in the HRD \citep{Bettis75}. However, as pointed out by \citet{Hurley98}, contributions from systems with other mass ratios should not be ruled out. Since no binarity was assumed in our method, we attributed all the inferred luminosity, derived from the measured fluxes in the $G$ band, to a single object. If one of the companions were significantly more massive than the other, its higher luminosity would dominate the photometric and spectroscopic information of the system, and the resulting parametrisation would be indistinguishable from that of a single star. We note, however, that the secondary sequence is embedded within a continuous rather blurred stellar distribution without a clear gap that separates it from the surrounding population. This prevents a definitive attribution of this feature to binaries.
\subsection{Asteroseismic correction}
\label{Sect_asteroseismic}
The polynomial calibration also presents some limitations for correcting the surface gravity of giants. Despite the \logg\ improvements for dwarfs from the astrometric approach (Sect. \ref{Sect_astrometric}), we explored a calibration aimed at giants, based on asteroseismology in its most rudimentary form, the \numax\ scaling relation \citep{Brown91}.
It has been empirically demonstrated that \numax\ is proportional to the ratio of the surface gravity over \teff$^{0.5}$ \citep[see][and references therein]{Li24}.  %
This in turn has routinely provided \logg\ values with precision levels in the range of 0.01-0.03 dex for red giant and subgiant stars \citep[e.g.][]{Pinsonneault14}. Therefore, we can use previously published seismic measurements to calibrate the \gspspec\ \logg\ to the seismic scale for stars at these evolutionary stages. The goal is to learn a correction 
$\Delta \log g_{\mathrm{seis}} \equiv \log g_{\mathrm{GSP}} - \log g_{\mathrm{seis}}$, which we approximate by
\begin{align}
\label{Eq_Stello}
    \Delta \log g_{\mathrm{seis}} &= \vec{c} \cdot \left[1, \log g_{\mathrm{GSP}}, {\rm [M/H]} , G, \frac{T_{\rm eff}}{5750~{\rm K}}, \log_{10} \left(\frac{L}{L_{\odot}}\right) \right] \\
    &= \vec{c} \cdot \vec{p} \nonumber,
\end{align}
where $\vec{c}$ is a conditional vector of coefficients, and $\vec{p}$ is the array formed by the terms inside the brackets. The luminosity term was computed as in \citet{deLavernyMRL26}. 
\par To collate a sample of stars for the calibration, we used \numax\ values for stars observed by \kepler\ \citep{KeplerPaper, Lund17, Yu18, Yu20}, K2 \citep{K2paper, Zinn22}, and the Transiting Exoplanet Survey Satellite \citep[TESS, ][]{TESSpaper, Hon21,Hatt23}.  %
To increase the number of seismic stars, we repeated the analysis of \citet{Hon21} on the TESS extended mission data cycle 2.  
We ended up with a total of 288,198 stars in the \gspspec\ sample with a \numax\ value. We deliberately included main-sequence stars, subgiants, and luminous giants to minimise extrapolation errors beyond the parameter coverage of our main TESS giant star sample.
\begin{figure}[!t]
    \centering
    \includegraphics[width=0.75\linewidth]{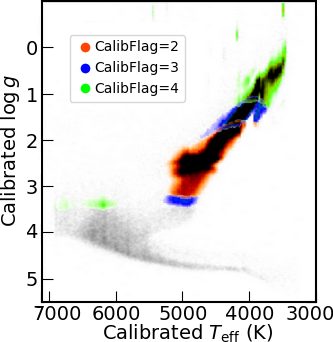}
    \caption{Kiel diagram indicating each calibration flag of the asteroseismic correction of \logg. The definition of \texttt{loggCalibFlag} is explained in Sect. \ref{Sect_Flags_Paramflags}.}
    \label{fig_seis_kiel_calib}
\end{figure}
\par Because Eq.~\ref{Eq_Stello} describes a simple linear relation across the GSP stellar parameters, it is expected that different regimes in the Kiel diagram result in different coefficients in \vec{c} for an accurate calibration of 
$\Delta \log g_{\mathrm{seis}}$. To identify these regimes and learn the corresponding \vec{c} coefficients, we trained shallow decision trees using the scikit-learn \texttt{DecisionTreeRegressor} \citep{scikit-learn} to partition the joint space described by stellar parameters. The output of the decision trees is the conditional prediction of $\Delta \log g_{\mathrm{seis}}$ based on a star's stellar parameters \citep[see the Condition column in Table 1 of ][]{Palicio26Calib}. The direct output of the decision trees, however, cannot be directly parametrised in the form of a linear relation, as required in Eq.~\ref{Eq_Stello}. Therefore, we approximated the decision-tree outputs in each partition with a fitted linear relation, resulting in the coefficients \vec{c} that are tabulated in Table 1 of \citet{Palicio26Calib}. The predicted $\Delta \log g_{\mathrm{seis}}$ from the linear relation admits a mean absolute error of 0.06 dex across the calibration sample. We note that we adopted a linear relation for simplicity, although a higher-degree polynomial can describe a more accurate calibration within each partition.
\par To help users decide when to adopt the seismic-based \logg\ correction, we derived the 5D Mahalanobis distance \citep{Mahalanobis1936} for each star to the centroid of the training set (see Appendix \ref{Sect_App_Mahalanobis}) and defined a specific flag based on it (see Sect. \ref{Sect_Flags_Paramflags}). In Fig.~\ref{fig_seis_kiel_calib} we show the stars for which the Mahalanobis distance is small (smaller than 5.13, \texttt{loggCalibFlag}=2), medium (between 5.13 and 7.13, \texttt{loggCalibFlag}=3), and large (larger than 7.13, \texttt{loggCalibFlag}=4) in a Kiel diagram obtained with calibrated parameters. 
\section{GSP-Spec results}
\label{Sect_GSP_Spec_results}
\subsection{Results from stacked spectra}
\label{Sect_GSP_Spec_Stacked_results}
\par
\begin{figure}
    \centering
    \includegraphics[width=0.99\linewidth]{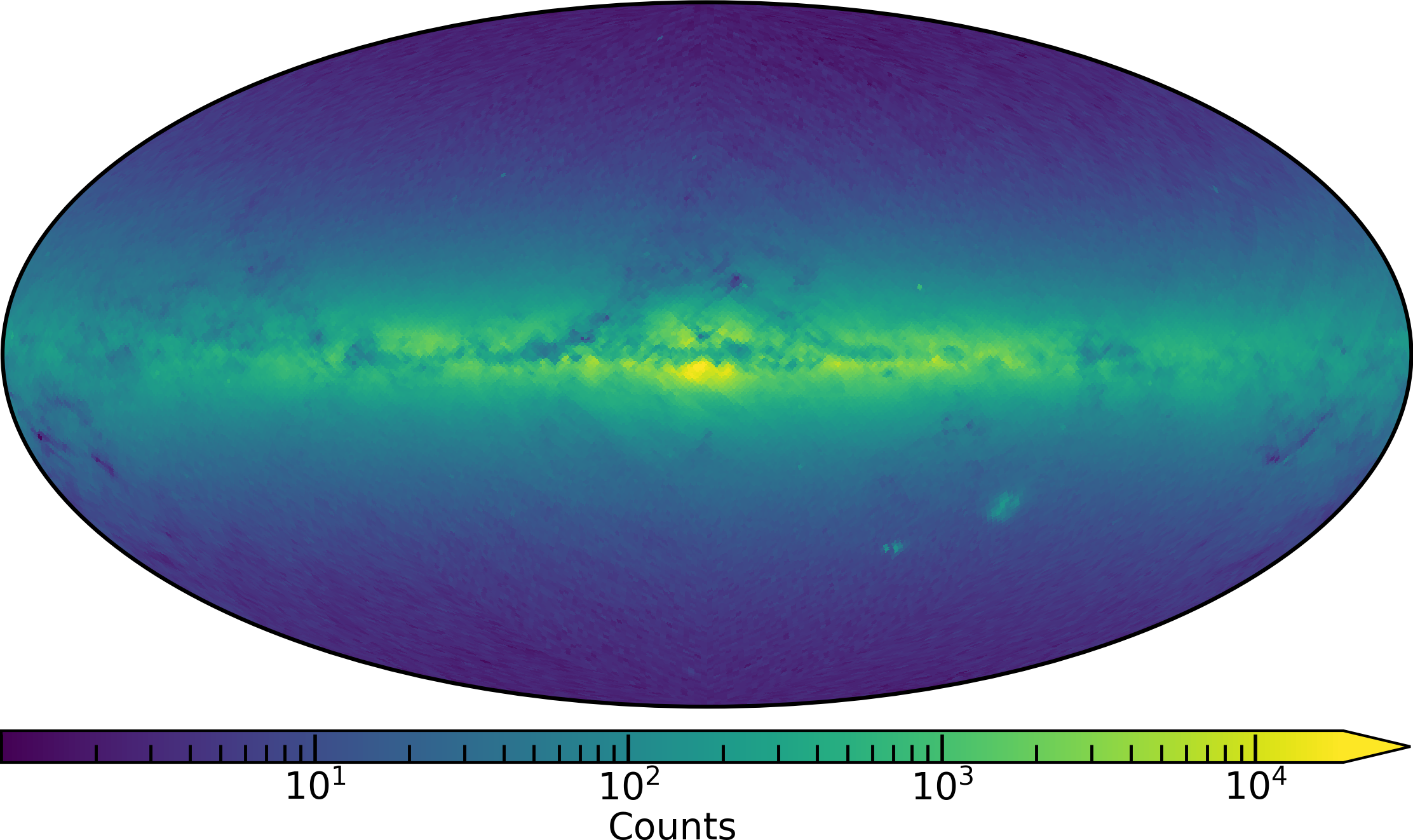}
    \caption{Sky distribution of the sources analysed by \gspspec. The values in the colour bar indicate the number of stars contained in each equal-size cell of 0.84 deg$^2$. This map was created using a HEALpix partition \citep{Healpix} of the celestial sphere with $\rm N_{side}=64$, which implies an angular resolution of $\sim$55~arcmin. The horizontal (vertical) axis corresponds to the longitudinal (latitudinal) Galactic coordinate $\ell$ ($b$).}
    \label{Fig_all_sky_gspspec}
\end{figure}

\begin{figure}[btph]
    \centering
    \includegraphics[width=0.99\linewidth]{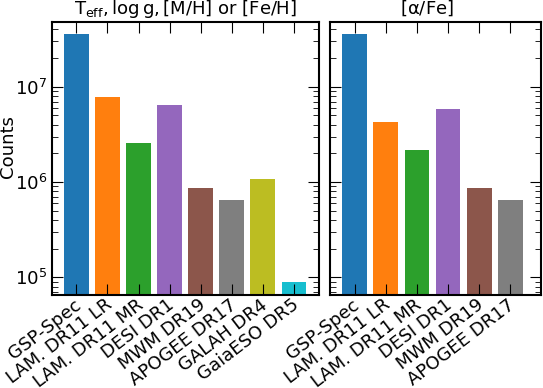}
    \caption{Comparison of the number of sources parametrised by different spectroscopic surveys. Left: Number of stars with estimates of \teff, \logg, and \met\ ($\rm [Fe/H]$ is used when no global metallicity is available). Right: Number of stars with measurement of \alphafe, when available. The surveys compared with \gspspec\ include LAMOST DR11, DESI DR1, Milky Way Mapper DR19, APOGEE DR17, GALAH DR4, and \textit{Gaia}-ESO DR5.}
    \label{Fig_surveys_comp}
\end{figure}

 \gspspec\ operations applied to stacked RVS spectra produced stellar atmospheric parameters for almost 35.75 million stars, covering all sky positions, as shown in Fig. \ref{Fig_all_sky_gspspec}. Based on this map, the full \gspspec\ sample tentatively contains sources from the disc and halo of the Milky Way, as indicated by the decrease in density with increasing absolute Galactic latitude, as well as some stars in the Magellanic Clouds, which are discernible in the bottom right quadrant of the map. For the vast majority of these stars, \gspspec\ has provided the four-parameter characterisation of their atmospheres, as Fig. \ref{Fig_surveys_comp} summarises. This implies 3.4 times more measurements of \teff, \logg, and \met\ than the combined LAMOST DR11 medium- and low-resolution surveys \citep{Cui2012,Zhao12}, and six times more \alphafe\ estimates than DESI DR1 \citep{DESIDR1, Koposov2026DESI}. Compared with other large ground-based surveys such as GALAH DR4 \citep{GALAHDR4}, APOGEE DR17 \citep{APOGEEDR17}, Milky Way Mapper DR19 \citep{Meszaros25}, and Gaia-ESO DR5 \citep{Gilmore22, Randich22, Hourihane23}, the number of spectroscopically analysed targets increases by more than one order of magnitude.
\par In contrast to ground-based surveys, in which the instrument configuration and exposure time can be optimised for each target under the prevailing observational conditions, RVS has continuously collected spectra as \gaia\ scanned the sky. This strategy, although offering many advantages (stability of the observing conditions, improved modelling of systematics, automatisation of spectrum reduction and characterisation, etc.), has the downside that no custom set-up is possible for individual sources because the exposure time and number of transits are determined by the satellite scanning law \citep{GaiaPaper16, Lindegren2010, Holl2023}. Consequently, the spectroscopic information collected by RVS spans a wide range of quality levels, affecting the accuracy and precision of the final stellar parametrisation. To account for these varying levels of reliability, we defined three working samples for the \gspspec\ atmospheric parameters, following the approach of \citet{GSPSpecDR3} for the \gaia\ DR3 data: the \textnothing{general} (GS, 32,130,497 stars), \textnothing{medium quality} (MQ, 9,503,176 stars), and \textnothing{high quality} (HQ, 4,674,293 stars) samples, ordered by increasing fidelity (see Appendix \ref{Sect_App_QSamples}). We refer to Appendix \ref{Sect_App_ANN} for the discussion of the results from the ANN pipeline.
\begin{figure*}
    \centering
    \includegraphics[width=1\linewidth]{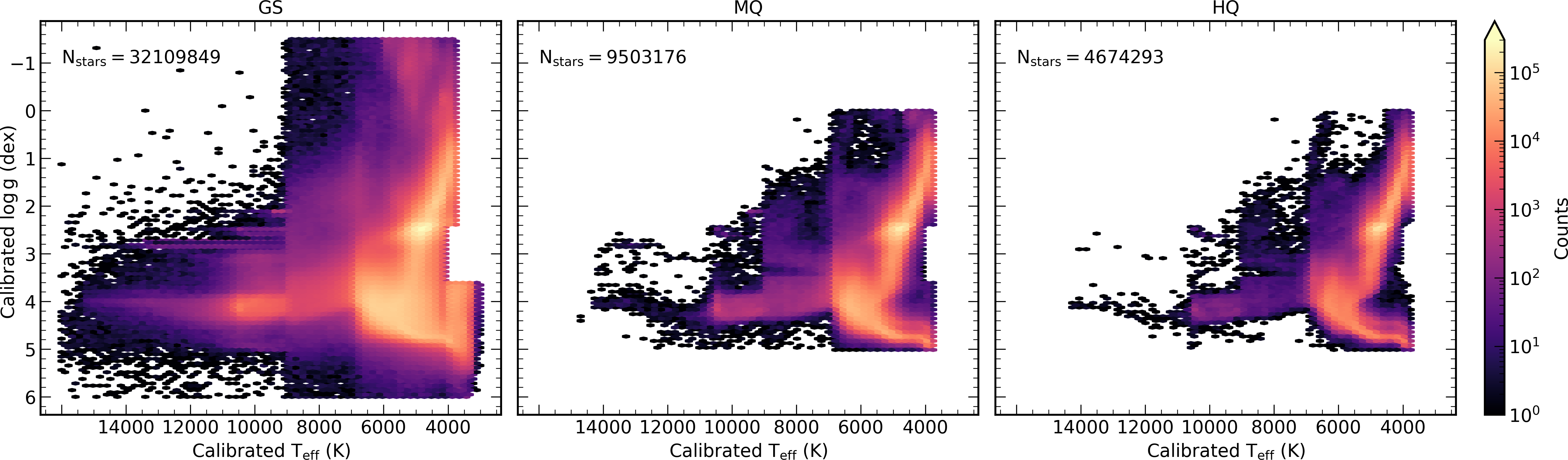}
    \caption{Kiel diagram, using the calibrated parameters, for the three quality samples defined in Appendix \ref{Sect_App_QSamples}, as indicated in the individual titles.}
    \label{Fig_QS_Kiel_diagrams}
\end{figure*}
\par For each quality sample introduced above, we represent the Kiel diagrams in Fig. \ref{Fig_QS_Kiel_diagrams} using the calibrated values of \teff\ and \logg. The \gspspec\ input sample is clearly dominated by stars cooler than $8{,}000$~K, although the effective temperature range extends from $\sim$3,000~K to 16,000~K. For all the quality selections, we distinguish the different stellar evolution regimes that form the Kiel diagram: we identified the upper main sequence as the expected rather flat \logg\ versus \teff\ relation in the hot regime ($\rm T_{eff}>8{,}000$~K), associated with stars of masses $\gtrsim 1.5-2.0 M_{\odot}$ \citep{Iben67, Cox83} that have ignited the CNO cycle \citep{Bethe39}, developing a convection core \citep{Cox68, BohmVitense92, schwarzschild58, Jermyn22}. At cooler \teff\ and $\rm \log g>3.5$ we observe, though distorted in the GS sample, the turn-off and the lower main sequence. The red giant branch emerges towards lower \logg\ as \teff\ decreases in the main sequence, in which the red clump can be inferred as a dense concentration of stars at $\log g\approx2.5$.
\begin{figure}
    \centering
    \includegraphics[width=1\linewidth]{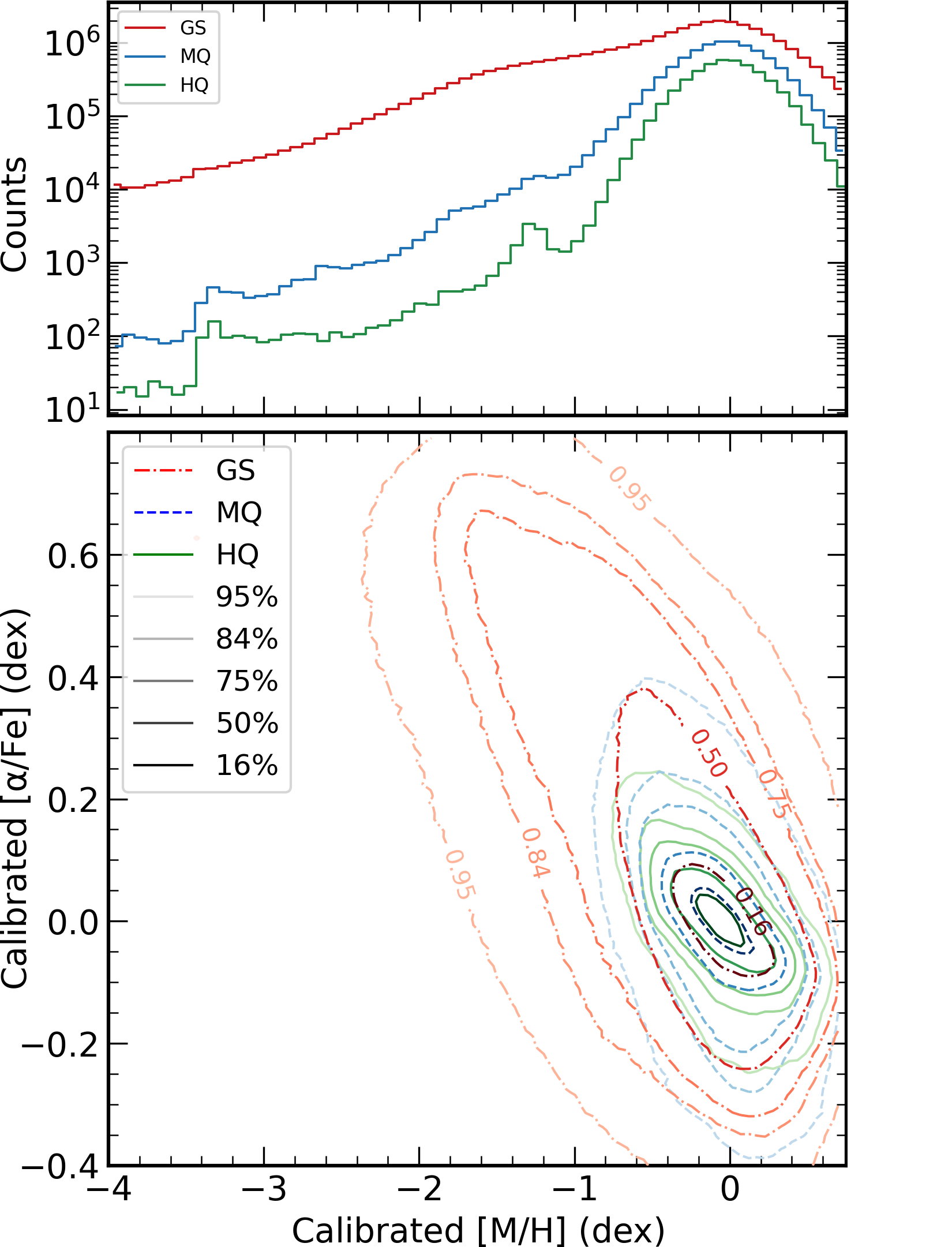}
    \caption{Distribution of the \gspspec\ input sample in chemical space for the three quality subsamples. Top: MDF. Bottom: \alphafe\ vs. \met\  diagram. The contour lines towards higher-density regions enclose the 95, 84, 75, 50, and 16 percentiles for the three quality measures (lowest: GS; middle: MQ; highest: HQ).}
    \label{Fig_Tinsley_QSamples}
\end{figure}
\par We continued to study the \gspspec\ atmospheric characterisation by exploring the statistics of their chemical parameters, \met\ and \alphafe. In particular, we examined the metallicity distribution function (MDF) and the \alphafe\ versus \met\ diagram, which are illustrated in the upper and lower panels of Fig.~\ref{Fig_Tinsley_QSamples}. The peak of the MDF around the solar metallicity shows that our sample is dominated by stars located in the solar neighbourhood, whose low \alphafe\ are also consistent with that of the thin-disc population (highest-density areas in the bottom panel). 
\par Two regimes in the MDF are clear, especially in the MQ and HQ samples: a bell-shaped profile for $\rm [M/H] \gtrsim -1$~dex, and an almost exponential distribution (linear in Fig. \ref{Fig_Tinsley_QSamples} since the vertical axis is on a log scale) when $\rm [M/H]\lesssim -1$~dex. The former mostly comprises thin-disc stars, as they exhibit the decreasing \alphafe\--\met\ trend associated with the chemical enrichment from Type~Ia SNe \citep[eg.][]{Matteucci89, Kobayashi98, Nidever14, Hayden15, Palicio23b}, which characterises the chemistry of the thin disc. In contrast, the exponential trend at lower metallicity is dominated by thick-disc stars, consistent with their enhanced \alphafe. Comparing the MDFs of the three quality samples, we note that approximately 90\% of this population is filtered out when the restrictive selection criteria (MQ and HQ) are imposed. This significant reduction in the number of estimates has two reasons: on one hand, their low content of metals implies weaker indicators of \met\ in their spectra, requiring a good distinction between the continuum and the absorption lines during the fitting. Secondly, because the thick-disc population is older and more vertically extended than that of the thinner component, it is dominated by fainter and more distant sources whose spectra present a low S/N, leading to a lower-quality \gspspec\ parametrisation. As reference, $\sim$70\% of the MQ metal-poor ($\rm [M/H]<-1$~dex) sample is located at heliocentric distances $d_H>2$~kpc, while this fraction reduces to $\sim$30\% for its metal-rich counterpart. Accreted stars, characterised by lower \alphafe\ in the metal-poor regime, if present, do not constitute a significant fraction of the volume analysed by \gspspec.
\par
\begin{figure}
    \centering
    \includegraphics[width=0.99\linewidth]{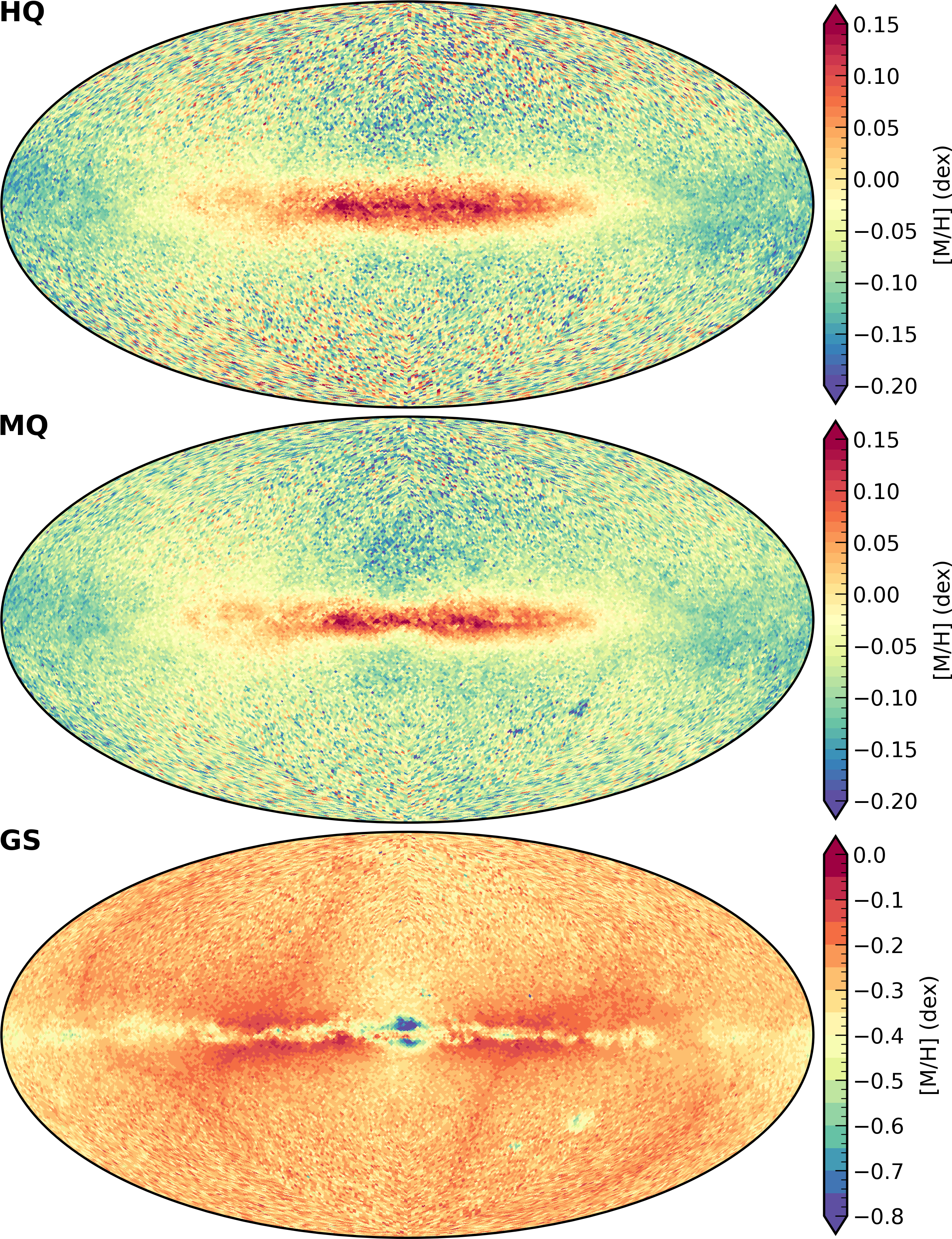}
    \caption{Sky projection of the median calibrated \met\ map. Each panel corresponds to a different quality selection: HS (top), MQ (middle), and GS (bottom) samples. The partition and axis convention is that of Fig. \ref{Fig_all_sky_gspspec}. }
    \label{Fig_all_sky_gspspec_met}
\end{figure}

 To further evaluate the scope of this chemical characterisation in terms of the Galactic populations, we investigated the chemical cartography of the \gspspec\ subsamples. More precisely, we project their maps of median calibrated values of \met\ and \alphafe\ on the sky in Figs. \ref{Fig_all_sky_gspspec_met} and \ref{Fig_all_sky_gspspec_alpha}, respectively. While the GS sample seems to be dominated by the metal-rich population of the solar neighbourhood (bottom panel), a more complex structure is revealed by the MQ and HQ subsets. For example, at latitudes close to zero ($b\approx 0^{\circ}$), the metallicity gradient of the thin disc is identified in the transition from its inner metal-rich component ($\rm [M/H]\gtrsim 0.10$~dex) to its more external and metal-poor regions ($\rm [M/H]\lesssim -0.10$~dex). Similarly, at central longitudes $|\ell| < 30^{\circ}$ and intermediate latitudes ($15^{\circ} \lesssim |b| \lesssim 50^{\circ}$), a high \alphafe\ metal-poor population is consistent with that of the thick disc. This predominance of the thick-disc component is expected because it is more radially concentrated and vertically extended than its thinner counterpart, which has a larger radial scale length and a smaller vertical scale height \citep{Bensby11, Cheng12, Bovy12, Bovy16, Boeche14, Hayden15, Kordopatis15, Pouliasis17, Mackereth19, Nandakumar20, Katz21}. At higher latitudes $|b|>50^{\circ}$, a mixture of nearby metal-rich and more distant metal-poor stars is observed.
\par It is worthwhile mentioning the low-median-metallicity region revealed by the GS subset in the direction of the Galactic centre ($\ell\approx 0^{\circ}$, $b\approx 0^{\circ}$). By dissecting the GS sample into bins of heliocentric distance, $d_H$, we verified that the population with $\rm [M/H]<-1$~dex emerges for $d_H \gtrsim 1.5$--$2$~kpc in the high-extinction regions of the disc. Consequently, we interpreted this result as an observational bias in favour of metal-poor stars: in the distant dusty regions of the Milky Way disc, low-metallicity giants are more likely to be detected because they are brighter than more metal-rich giants and dwarfs \citep{Kordopatis13}. This is supported by the agreement between the $\rm [M/H] < -0.3$~dex regions near the plane and the highest-reddening areas ($E_{BP-RP} > 1.56$~mag) in Fig.~1 of \citet{Barbillon26}, and those with high extinction from \citet{Lallement22} and \citet{Vergely22} ($E_{BP-RP} > 4$~mag). Similar coincidences were also found with the extinction map obtained from the results of \citet{GSPPhotDR3}\footnote{\url{https://www.cosmos.esa.int/web/gaia/dr3-what-is-in-between-the-stars}}. Our interpretation is consistent with the identification of the Magellanic Clouds as metal-poor structures in the bottom panel of Fig. \ref{Fig_all_sky_gspspec_met}. Despite the high intrinsic brightness of metal-poor giants, strong extinction and large distances cause their spectra to have a relatively low S/N, leading to lower-quality atmospheric parametrisation, and therefore, exclusion from the MQ and HQ samples. Moreover, the \alphafe\ maps of the MQ and HQ samples show two arc-shaped features in opposite regions of the sky, crossing the ecliptic poles, that are characterised by supersolar \alphafe\ values. As reported in \citet{GSPSpecDR3}, these structures have no astronomical origin, but are a consequence of the \gaia\ scanning law, which oversamples these regions of the sky and allows us to collect the data of fainter and likely more distant objects of the thick disc and halo.
\par
\begin{figure*}[bthp]
    \centering
    \includegraphics[width=0.98\linewidth]{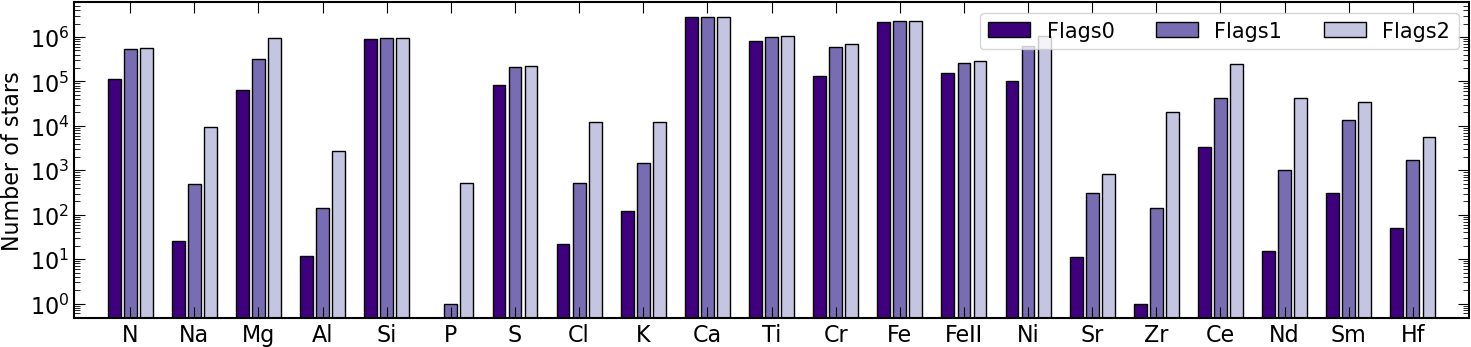}
    \caption{Number of abundance estimates per chemical element for the stars in the HQ sample. Each subset corresponds to a different combination of abundance flags (Sect. \ref{Sect_Chem_Abund_Flags}), ranging from lower (lavender bars) to higher quality (dark purple bars). The naming \texttt{FlagN} refers to the maximum value imposed on the \texttt{XUpLim} and the \texttt{XUncer} flags for the {X} element.}
    \label{Fig_Stat_abundances}
\end{figure*}

 In addition to the atmospheric parameters, \gspspec\ determined the chemical abundances from combined spectra when the S/N from CU6 was sufficiently high (see Table \ref{tab_abund_snrmin}). This produced a total sample of 3,267,383 stars with one abundance estimate at least. More precisely, the distribution of the abundance determination per chemical element follows the distributions presented in Fig. \ref{Fig_Stat_abundances}, where the [Ca/Fe] estimates dominate, as expected from the presence and strength of the Ca\,\textsc{ii} triplet in the RVS domain. As for \gaia\ DR3, our chemical characterisation mainly concerns $\alpha$ elements, iron-peak elements, and nitrogen, and we were only able to determine abundances of new elements  (Na, Al, P, Cl, K, Sr, Sm, and Hf) and species beyond strontium ($ Z\geq38$) in a few optimistic scenarios. We refer to Sect. \ref{Sect_Chem_Abund_Flags} and Sect. 5.2 in \citet{Palicio26Calib} for guidance on the proper use of \gspspec\ abundances, and to Sect. 16.4.9.1 in \citet[][]{OnlineDocDR4} for their detailed quality assessment.
\subsection{Results from epoch spectra}
\par As mentioned above, \gspspec\ parametrised the atmospheres of 8\,475 Cepheids and RR Lyrae stars from their epoch spectra based on a total of $\sim 188{,}000$ individual observations. To illustrate the performance of \gspspec\ on the analysis of  variables sources, we considered the example of the classical Cepheid DT Cyg  (\gaia\ DR4 \texttt{source\_id} = 1853025642297186688), and we refer to Sect.~16.4.9.1 in \citet{OnlineDocDR4} for the case of the RR Lyrae star CS Eri. For each transit observation at Julian date (JD), we computed the pulsation phase as $\phi = \{JD/P\} + \phi_0$, where  $\{...\}$ denotes the decimal part, while the period $P$ was 2.498~d \citep{Ripepi23}. An offset term $\phi_0$ was added to set the maximum \teff\ at zero phase, as is commonly done in the literature.
\par
\begin{figure}[hbtp]
    \centering
    \includegraphics[width=1\linewidth]{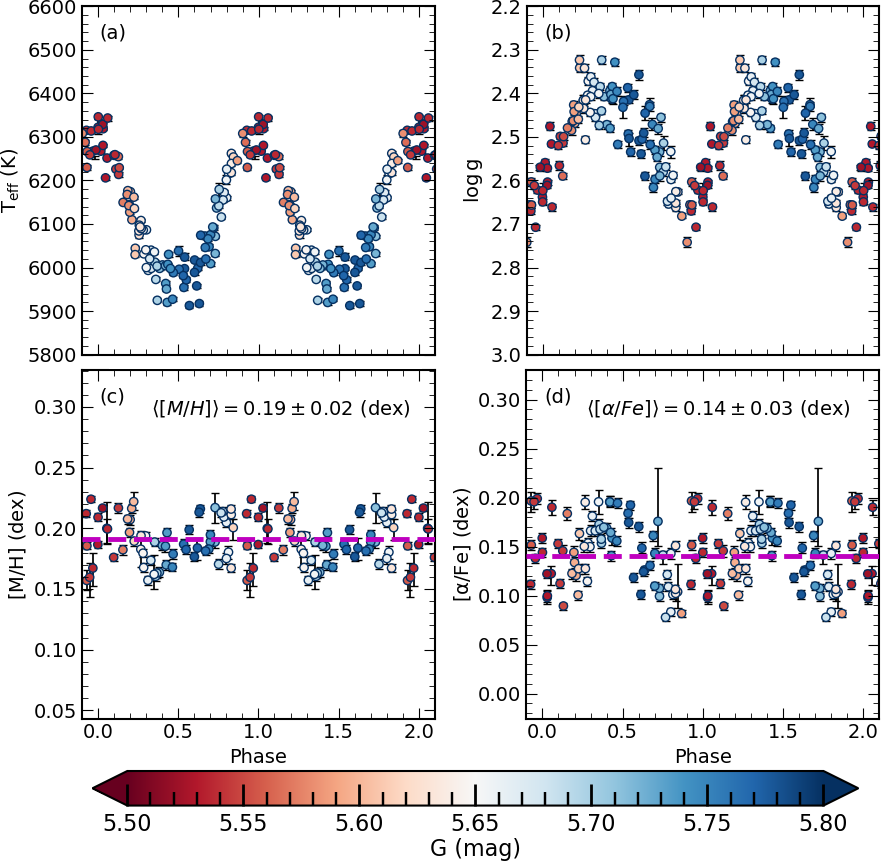}
    \caption{\gspspec\ epoch parametrisation of the classical Cepheid DT Cyg, whose \texttt{source\_id} is 1853025642297186688. Panels (a)--(d): \teff, \logg, \met, and \alphafe. The text annotations indicate the weighted mean (dashed magenta lines) and standard deviation of \met\ and \alphafe, and the colour bar denotes the apparent magnitude in the $G$ band at each phase \citep{Sartoretti26, Lobel26}. Two cycles are shown to enhance the periodicity of the pulsation.}
    \label{Fig_EpochAtmParamCepheid}
\end{figure}

 Figure \ref{Fig_EpochAtmParamCepheid} shows the epoch parametrisation of DT Cyg. Only epoch data with associated uncertainties ${\rm \delta }T_{\rm eff}{\rm <125}$~K, $\rm \delta \log g<0.25$ dex, and a goodness-of-fit indicator $\log \chi^2\leq -3$ were considered. We inferred the pulsation of this Cepheid from the variation in \teff\ and \logg\ with the phase: at its hottest stage (phase=0), the star is at its maximum luminosity and minimum radius (the surface gravity is maximum). As it expands, the atmosphere becomes cooler while the brightness of the star decreases, completing one half of the pulsation cycle (phase = 0.5). The process is then reversed in a non-symmetric fashion, as evidenced by the difference in magnitude at the same \teff\ during contraction and expansion. This asymmetry is clear since the magnitude at \teff\ ${\rm {\approx}}$~6{,}150~K is $G\approx 5.9$~mag while expanding (phase $\approx 0.2$) and $G\approx 5.7$~mag while contracting (phase $\approx 0.75$).
\par In contrast to \teff\ and \logg\,, which are expected to vary during the pulsation, the metallicity and \alphafe\ abundance must remain constant. However, since epoch spectra usually have a low S/N, the \gspspec\ parametrisation results are of lower quality than those from stacked spectra, and they consequently lead to larger uncertainties, which especially affect the estimation of \met\ and \alphafe\ as the spectrum is less sensitive to them. We therefore filtered out the worst estimates by performing a $2\sigma$ clipping on \met\ and \alphafe, even though this implies excluding most of the data points. This led to a mean estimate of $\rm [M/H]_{DT Cyg} = 0.19 \pm 0.02$~dex and $\rm [\alpha/Fe]_{DT Cyg} = 0.14\pm0.03$~dex. The comparison of this value with the literature is not straightforward because a wide range of [Fe/H] values (a proxy for \met) has been reported for this Cepheid. The published values span from $-0.15$~dex \citep{GarciaPerez21} and $0.13$~dex \citep{Luck81} to $0.09\pm0.05$~dex \citep{Prugniel11} and $0.10$--$0.16$~dex \citep{Andrievsky13}. In addition, \citet{Takeda13} reported values as high as $0.18$~dex for a particular observation, with a minimum of $-0.02$~dex and a mean value of $0.08\pm0.06$~dex over their sample of observations. The only literature value of $\rm [\alpha/Fe]_{DT\,Cyg}$ that we found is $-0.02$~dex from \citet{GarciaPerez21}. However, as noted above, our measurement of $\rm [Fe/H]_{DT\,Cyg}$ differs from that study by more than 0.3~dex.
\par
\begin{figure}[h]
    \centering
    \includegraphics[width=0.99\linewidth]{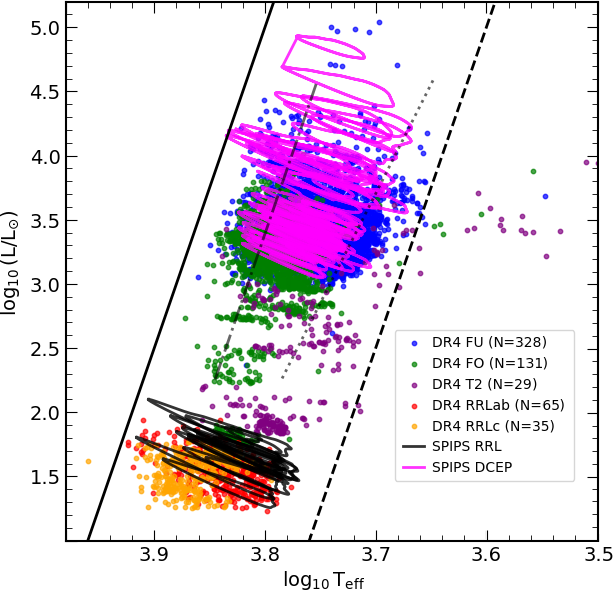}
    \caption{HR diagram for the best sample of Cepheids and RR Lyrae in \gaia\ DR4. The number of different targets associated with each type of pulsation (FU, FO, T2, RRab, and RRc as defined in the text) is indicated. The best SPIPS models (which appear with pulsation loops for each star) are overplotted for Cepheids and RR Lyrae stars. The blue and red edges of the instability strip we considered for the validation process (common for Cepheids and RR Lyrae) are indicated by dark solid and dashed lines, respectively (see also the text). The instability strip edges provided by \citet{deka24} in their Table D1 for fundamental Cepheids (with set A for convection parameters) are indicated for comparison.} 
    \label{fnn2_IS_inL}
\end{figure}

 We validated epoch parameters determined by \gspspec\ for Cepheids and RR Lyrae stars by defining a specific set of flags for these estimates. We initially considered a high-quality reference sample (hereafter golden sample) by imposing S/N $> 5$, a goodness-of-fit $\log \chi^2 < -2.5$, and a relative precision on \teff\,  and \logg\,  better than 5\%. The HR diagram of the resulting golden sample is represented in Fig. \ref{fnn2_IS_inL}, where we highlight the different pulsation types: fundamental (FU, blue points) and first-overtone (FO,  green points) pulsators, Type 2 (T2, magenta points) Cepheids, and ab-type (red points) and c-type (orange points) RR Lyrae stars. As reference, we include the spectro-photo interferometry of pulsating stars \citep[SPIPS, see][]{Merand15} models obtained for Cepheids and RR Lyrae stars by \citet{Trahin21} and \citet{Bras24}. The pulsating cycles of the best SPIPS models for Cepheids (magenta) and RR Lyrae (black) are consistent with DR4 data, as shown in the figure. This allowed us to validate the pair ($T_\mathrm{eff}$, $\log g$) at first order for the best-quality data of DR4. The edges of the instability strip (IS) were arbitrarily set to include most of the Gaia DR4 best measurements obtained for all types of pulsation, including Cepheids and RR Lyrae stars. The purpose here was not a detailed comparison with the literature for all types of stars, but instead to set a common reference that serves to validate the data. We thus considered arbitrarily $\log g=14 \log_{10}\left(T_\mathrm{eff}\right)-52.25$ and $\log g=14 \log_{10}\left(T_\mathrm{eff}\right) -49.5$ for the blue and red edges, respectively. The limits in $\log g$ were set to 0.25 and 5. Nevertheless, to facilitate comparison with the literature, we convert in Fig.~\ref{fnn2_IS_inL} the $\log g$ values into luminosities using the method presented in \citet{deLavernyMRL26}. In this figure, we also indicate the edges of the IS provided by \citet{deka24} in their Table~D1 for Cepheids that pulsate in the fundamental mode (FU) considering convection set A. These edges seem tighter, but more investigations are needed to understand this result. A more detailed validation of the \gspspec\ epoch parameters can be found in Sect. 16.4.8.2 of \citet{OnlineDocDR4}.
\section{Flags and recommendations}
\label{Sect_flags}
\par Since \gspspec\ analysed the spectra of a vast number of sources with multiple stellar characteristics, observational setup, and instrumental performance, the quality of the resulting products varies widely. To help users assess the reliability and applicability of these results, we introduced a system of quality indicators for \gaia\ DR3 in \citet{GSPSpecDR3}, called flags, which provide concise information on the quality of the \gspspec\ parameters and the contexts in which they can be safely used. With this purpose, we revisited the definitions of the DR3 flags and defined new ones to guide users in their use of \gspspec\ products. As in \citet{GSPSpecDR3}, each flag is assigned a position in a string of characters, where the information is encoded as integers. For clarity, we classified the flags into two categories: parameter flags, and chemical abundance flags. They are summarised in Tables~\ref{tab_parameter_flags} and \ref{tab_abundance_flags}, respectively. The following subsections detail these families of flags, which apply to the epoch and stacked parametrisations.
\subsection{Parameter flags}
\label{Sect_Flags_Paramflags}
\par The first 15 flags concern the quality of the spectrum and its implications for the reliability of the inferred parameters. The definitions for the first 12 flags are largely similar to those introduced in \citet{GSPSpecDR3}, with some extensions of the \texttt{extrapol} flag to cover new parametrisation regimes. 
\par The \texttt{vbroadTGM} and \texttt{vradTGM} groups of flags\footnote{T, G, and M stand for $T_{\mathrm{eff}}$, $\log g$, and $[M/H]$, respectively.} provide information about the bias induced on the atmospheric parameters by an incorrect estimation of the broadening and the line-of-sight velocity, respectively. Since \citet{GSPSpecDR3} assumed $v_{\rm broad}=0$~km\,s$^{-1}$ for the \gspspec\ processing, the \texttt{vbroadTGM} flags were defined for \gaia\ DR3 by exploring the changes in the output atmospheric parameters when a synthetic input spectrum was convolved with a non-zero rotational velocity, \Vsini\,, assumed to dominate the total broadening. Depending on the amplitude of the induced bias, \texttt{vbroadTGM} ranged from 0 (small bias) to 2 (large bias). In cases of extreme biases, \texttt{vbroadTGM} was set to 9, and some atmospheric parameters were discarded \citep[see Table~C.1 in][]{GSPSpecDR3}. In \gaia\ DR4, the \texttt{vbroadTGM} flags now only apply to the parameters inferred from low S/N spectra (S/N$<$15) because these were analysed assuming $v_{broad} = 0$~km\,s$^{-1}$, as for \gaia\ DR3. We refer to Table~C.1 in \citet{GSPSpecDR3} for the definitions of \texttt{vbroadT}, \texttt{vbroadG}, and \texttt{vbroadM}.
\par The criterion for \texttt{vradTGM} is similar to that for \texttt{vbroadTGM}. We evaluated how an artificial Doppler shift in the input spectra affects the parameters. Based on the resulting bias, we distinguished four scenarios for \texttt{vradTGM}: those that produce small (0), intermediate (1), large (2), and extreme (9) variations in the output, where the latter case leads to some filtering. The conditions for the assignment of the \texttt{vradT}, \texttt{vradG}, and \texttt{vradM} flags did not differ from those described in Table C.2 of \citet{GSPSpecDR3}. 
\par As explained in Sect.~\ref{Sect_2_pipeline}, \gspspec\ accounts for the uncertainties in the flux of the input spectra to estimate those of the atmospheric parameters. Consequently, noisier spectra would lead to larger uncertainties in \teff, \logg, \met, and \alphafe, and vice versa. Based on these uncertainties, the \texttt{fluxNoise} flag was introduced to classify stars according to their atmospheric parameter precision, ranging from \texttt{fluxNoise}=0 (very precise estimates) to 9 (extremely large uncertainty in \teff\ or \logg), with five intermediate scenarios. We retained the original conditions for \texttt{fluxNoise} from Table~C.3 of \citet{GSPSpecDR3}, although they are now applied to the mean values of the atmospheric parameters.
\par In contrast, the \texttt{extrapol} flag, which quantifies the degree of extrapolation in the parameter space, was updated to account for the extension of the synthetic grid (see Sect. \ref{Sect_grids}). More precisely, the maximum effective temperatures were extended from 7{,}625~K and 9{,}000~K to 12{,}000~K and 15{,}000~K. Similarly, the lower limit in \logg\ for \texttt{extrapol} = 0 increased from 0.25~dex to 1.0~dex. The explanation for the different values of \texttt{extrapol} is summarised in Table \ref{tab_cond_extrapol}.
\par The flags that provide information on features in the input spectrum remain unchanged. This includes \texttt{negFlux}, whose value is 0 when the flux throughout the entire spectrum is positive, 1 when the number of wavelength points with negative flux is one or two, and 9 when this number exceeds two. Similarly, \texttt{nanFlux} is set to 9 when at least one $wlp$ has a non-numeric flux value; otherwise, \texttt{nanFlux} = 0. Sources whose spectra present emission lines, as detected by CU6 \citep{Fremat26}, are assigned \texttt{emission} = 9. Finally, when no variations are observed in the atmospheric parameters after the 100 input realisations, the \texttt{nullFluxErr} flag is set from 0 to 9. This indicates either null uncertainties in the input fluxes, forced convergence of the parameters to the same values, or both.
\par We introduced a new flag, named \texttt{validVbroad}, to indicate whether CU6 was able to determine \vbroad\ \citep{Royer26}. In such cases, its value is set to 1 for sources with mean uncalibrated \teff\ hotter than $8{,}000$~K, and to 0 otherwise (mean uncalibrated $T_{\rm eff} \leq 8{,}000$~K). When no measurement of \vbroad\ was possible, \texttt{validVbroad} is set to 9. Similarly, the variability of the source is indicated by the \texttt{variabilityFlag}, whose value is 0 when no sign of variability was detected by CU7 \citep{Eyer26}, and 1 otherwise.
\par We distinguish multiple scenarios for cool M-type stars through \texttt{Mflag}, whose value depends on the maximum flux of the normalised spectrum ($Flux_{\max}$) as summarised in Table \ref{tab_cond_Mflag}: \texttt{Mflag}=0 if $Flux_{\max} < 1.2$, \texttt{Mflag}=1 if $1.2 \leq Flux_{\max} < 1.4$, \texttt{Mflag}=2 if $1.4 \leq Flux_{\max} < 1.6$, and \texttt{Mflag}=3 if $Flux_{\max} \geq 1.6$. If $Flux_{\max}$ cannot be computed, \texttt{Mflag} is set to 9. We used this definition for \texttt{Mflag} because we noted that the normalisation of the spectra received by \gspspec\ for cool M-type stars, though mostly effective in setting the median flux to unity, cannot account for the steep-slope characteristic of these stars (Cristi-Cambiaso et al., in prep.). This slope is caused by the pseudo-continuum discussed in Sect.~\ref{Sect_MainImpro}. As a result, the fluxes in some regions of the observed spectra can lie significantly above unity, unlike the synthetic models, which have a pseudo-continuum below unity. This might lead to unreliable results.
\par The value of \texttt{loggCalibFlag} is given by the correction adopted for calibrating \logg\ (see Table \ref{tab_cond_calibflag}). For stars hotter than $T_{\rm eff}>9{,}000$~K, we applied the polynomial correction in the form of Eq.~\ref{Eq_2D_fit} and set \texttt{loggCalibFlag} to 0. For cooler stars, we took the difference between the value $\log g=3.5$ (3.0 if $S/N<10$) and the astrometric surface gravity into account: when this difference did not exceed $1\sigma$, the astrometric calibration was used and \texttt{loggCalibFlag} was set to 1. When none of the previous conditions were satisfied, we implemented the calibration based on asteroseismology (Eq. \ref{Eq_Stello}), with three separate scenarios: \texttt{loggCalibFlag}=2 for $D<5.13$, \texttt{loggCalibFlag}=3 for $5.13\leq D<7.13$, and \texttt{loggCalibFlag}=4 for $D\geq7.13$, where $D$ is the 5D Mahalanobis distance between the star and the centroid of the training sample (see Appendix \ref{Sect_App_Mahalanobis} for more details).
\subsection{Chemical abundance flags}
\label{Sect_Chem_Abund_Flags}
\par The quality of \gspspec\ estimates of chemical abundances is determined by two main factors. The first factor is related to the significance of the abundance determination with respect to a detectability threshold, named upper limit. This limiting value depends on stellar atmosphere physics (e.g. line broadening and depth variation with atmospheric parameters and elemental abundance), atomic data (e.g. line lists and oscillator strengths), instrumental and observational characteristics (e.g. S/N, LSF, and number of transits), and the quality of the \gspspec\ spectral fitting ($\log\chi^2$, uncertainty in \met).
\par The second factor concerns the proper estimation of the abundance uncertainty. Since the maximum abundance value covered by the reference grids is $\rm [X/Fe]=+2.0$~dex, its associated upper confidence limit (i.e. the 84th percentile, $P_{84}$) for a high abundance value can exceed this maximum. In such cases, \gspspec\ automatically sets this percentile to $+2$~dex, resulting in an underestimated upper uncertainty (i.e. $P_{84}-P_{50}$ is artificially small because $P_{50}$ is close to $+2$~dex). This effect is particularly important for sources with low S/N spectra because random realisations are more likely to yield high $\rm [X/Fe]$ values.
\par For these detectability thresholds and the underestimated uncertainty scenarios, \citet{GSPSpecDR3} introduced the flags \texttt{XUpLim} and \texttt{XUncer}, respectively \citep[for their definition, we refer to Tables C.9 and C.10 in ][]{GSPSpecDR3}. As for the parameter flags, they present values from 0 to 2 in decreasing quality, while 9 is reserved for abundances filtered out. The computation of \texttt{XUpLim} and \texttt{XUncer} involves a set of coefficients, $C_n$, that were extended to account for the new elements (see Table \ref{tab_coeffs_xuplim_xuncer}). 
\subsection{Recommendations}
\label{Sect_Recommend}
\par In order to make proper use of the data, we recommend starting with a preliminary selection of stars whose first 12 parameter flags are zero (i.e.\ flags from 0 to 11 in Table~\ref{tab_parameter_flags}). This would reduce the sample from $\sim$35.8 to $\sim$3.2 million stars (9\% of the full \gspspec\ catalogue). Then, the specific selection criteria are to be applied for the scientific case of interest, and depending on the sample volume, it can be considered to relax the initially imposed conditions or exclude additional sources using flags from \texttt{validVbroad} to \texttt{loggCalibFlag}. If the study is focused on a specific stellar type, \texttt{variabilityFlag}, \texttt{Mflag}, and \texttt{loggCalibFlag} can simplify the selection.
\par We emphasise that calibration is always required, whether adopting those described here or a custom calibration. When calibrated \logg\ values from the \gaia\ archive are used, special attention should be paid to the adopted correction method to avoid over-interpreting the results.
\par Before the individual chemical abundances are explored, a careful selection based on the atmospheric parameters should be performed because the determination of the former assumes fixed values for the latter \citep[see Sect.~6.4 in ][]{GSPSpecDR3}. We recommend starting with \texttt{XUpLim} and \texttt{XUncer} flags lower than or equal to one, and then relaxing or tightening the conditions depending on the resulting sample \citep[see some application examples in ][]{Contursi23, Contursi24}. Although we recommend using calibrated abundances rather than their uncalibrated counterparts, these corrections should be regarded as a first guess because they were not derived with a focus on any particular stellar type. Consequently, custom calibrations for specific targets must be more appropriate. This is especially important for elements with atomic number $Z>38$, as the limited literature makes the proper estimation of \gspspec\ biases more challenging.
\par In addition to the flags, we provide in Sect.~6 of \citet{Palicio26Calib} an additional selection criterion designed to clean the abundances of outliers and poorly estimated values. This method is based on the application of the support vector machine algorithm \citep[SVM;][]{Vapnik95, BenHur01} to separate the \gspspec\ abundances that are expected to differ by less than 1$\sigma$ from the literature. 
\section{Conclusions}
\label{Sect_conclusions}
\par The \gspspec\ module has analysed the stacked spectra of more than 35.7 million stars collected by the on-board RVS instrument during the nominal \gaia\ mission (66 months), 95\% of which have magnitudes in the range $2<G<15.25$~mag. This leads to the largest catalogue of atmospheric parameters to date, which exceeds by a factor of 3.4 at least those obtained by the largest ground-based surveys. After post-processing, these parameters show median deviations with respect to the literature of ${\rm |\Delta }T_{\rm eff}{|\approx 50}$~K, ${\rm |\Delta \log }g{\rm |\approx 0.12}$~dex, and $\rm |\Delta [M/H]|\approx \Delta [\alpha/Fe]\approx 0.05$~dex, although these discrepancies become stronger at high \vbroad\ or low S/N values.
\par The mapping of \gspspec\ output revealed that the input samples are dominated by the disc components and the halo, while a small fraction of Magellanic Cloud sources were also parametrised. When exploring the sky distribution of metals and $\alpha$-elements, we can discern the thin-thick disc transition as the absolute value of latitude increases, and that associated with longitude as moving from inner to outer regions. Halo stars are also identified when the heliocentric distance exceeds 3.5~kpc at high latitudes. Additionally, the sky projection of \gspspec\ metallicities reveals the gradient in \met\ of the thin disc. This gradient, identified in the \gspspec\ data, was also confirmed within DPAC \citep[see Sect. 16.4.4.1 in][]{OnlineDocDR4} using a cleaner \gspspec\ sample and with open clusters by \citet{CastroGinard26}.
\par In addition to the analysis of the stacked spectra, \gspspec\ parametrised the atmospheres of 8,475 pre-selected Cepheids and RR Lyrae stars at different epochs from their individual transit observations, comprising more than $188{,}000$ epoch spectra. This specific performance allowed us to track the variation in their atmospheric parameters with pulsation phase, which is highly consistent with that seen in epoch photometry (Fig. \ref{Fig_EpochAtmParamCepheid}).
\par For the particular case of surface gravities, we provided two additional corrections to further reduce their biases: one correction that uses astrometry, and another correction based on asteroseismology (Sect. \ref{Sect_astrometric} and Sect. \ref{Sect_asteroseismic}, respectively). The former improves the lower main sequence (Fig. \ref{fig_density_atm_param_astromlogg}), and the later is more effective for giants (Fig. \ref{fig_seis_kiel_calib}). The choice of each calibration is indicated by \texttt{loggCalibFlag}, as explained in Sect.~\ref{Sect_Flags_Paramflags} and Appendix \ref{Sect_App_Mahalanobis}.
\par In addition to the atmospheric parameters, \gspspec\ estimated the individual chemical abundances of 20 elements, as well as the abundance of singly-ionised iron for $\sim$306,000 stars with supersolar temperatures. This includes 8 new chemical species (Na, Al, P, Cl, K, Sr, Sm, and Hf), whose abundances were calibrated and flagged following the method adopted for \gaia\ DR3. However, no proper quality assessment was possible for most of them since the literature is scarce. In total, 3,267,383 objects present one abundance determination at least. We refer to Sect.~8 in \citet{Palicio26Calib} for the conclusions concerning the chemical abundances. 
\par The additional 32 months of observations between \gaia\ DR3 and DR4, together with updates to the \gspspec\ performance, improved the results significantly. The comparison of \gspspec\ atmospheric parameters between the two data releases showed small median variations in all quality samples defined for \gaia\ DR3, with most estimates closely following the one-to-one relation. The most notable improvement was made for the precision: the uncertainties in \teff, \logg, and \met\ were reduced by approximately a factor of $2$, while those in \alphafe\ improved by a factor of $\sim 3$. A similar trend was found for most chemical abundances: N, Si, S, Ca, Ti, and Cr improved by a factor of $\sim 2$, increasing to $\sim 2.3$ for the uncertainties in [FeII/H] and [Ni/Fe] \citep[see Sect. 16.4.9.1 in ][]{OnlineDocDR4}. Finally, the uncertainties in N, Mg, and the heavy elements (Zr, Ce, and Nd), although reduced, showed more modest improvements.
\par The reported quality of the stellar characterisation delivered by \gspspec\ suggests that even larger gains can be expected for \gaia\ DR5 (anticipated no earlier than 2030), covering the totality of the extended mission (10.5 yr of observations). This further demonstrates the scientific potential of space-based stellar spectroscopy, also in the context of the future \gaia\ NIR mission.
\section*{Data availability}
\gspspec\ products are available through the \href{https://gea.esac.esa.int/archive/}{\gaia\ Archive}. Atmospheric parameters derived from stacked spectra are provided in the \textsc{ap\_rvs} table, epoch atmospheric parameters and abundances in \textsc{ap\_rvs\_epoch}, and chemical abundances derived from combined spectra in \textsc{ap\_chem}. Detailed descriptions of these tables are given in Sects. 25.4.1, 25.4.6, and 25.4.7 of \citet{OnlineDocDR4}. The \textsc{ap\_rvs} table also incorporates the $\rm [Fe/H]$ abundance computed as $\rm [Fe/M]+[M/H]$, where $\rm [Fe/H]$ is extracted from individual iron lines and \met\ results from the global fit of the spectrum. Finally, \gspspec\ contributed with 1,287,066 stars to the consolidated set of parameters included in \textsc{gaia\_source} \citep[Sect. 3.3 in ][]{Creevey26}.
\begin{acknowledgements}
We thank the anonymous referee for their helpful suggestions and corrections, which improved the quality of the manuscript. We are also grateful to G. Contursi for his work on the identification of lines for the newly added elements. We thank R. Culpan for sharing his catalogue of blue horizontal branch stars \citep{Culpan24}, used during the revision of this work.
This work has made use of data from the European Space Agency (ESA) mission {\it Gaia} (\url{https://www.cosmos.esa.int/gaia}), processed by the {\it Gaia} Data Processing and Analysis Consortium (DPAC, \url{https://www.cosmos.esa.int/web/gaia/dpac/consortium}). Funding for the DPAC has been provided by national institutions, in particular the institutions participating in the {\it Gaia} Multilateral Agreement.
Part of this work is supported by the ERC Grant (ERC Advanced Grant ChronoGal, GA 101201412). Funded by the European Union. Views and opinions expressed are however those of the author(s) only and do not necessarily reflect those of the European Union or the  European Research Council Executive Agency (ERCEA). Neither the European Union nor the granting authority can be held responsible for them.
P.A.P acknowledges financial support from the Agencia Estatal de Investigación (AEI) through the Severo Ochoa Centre of Excellence accreditation awarded to the Instituto de Astrofísica de Canarias, grant CEX2025-001609-S, funded by MICIU/AEI/10.13039/501100011033.
ARB acknowledges support from the Australian R.W. Hunstead Gift at the Sydney Institute for Astronomy, University of Sydney, through the Distinguished Hunstead Visitor fellowship.
NCC acknowledges funding provided by the Observatoire de la Côte d'Azur and the Agence Nationale de la Recherche through the AERIAL labcom (ANR-24-LCV1-0002).
D.S. is supported by the Australian Research Council (DP250104267).
N.N. acknowledges the support of the French Agence Nationale de la Recherche (ANR) under grant ANR-23-CE31-0009-01 (Unlock-pfactor).
TTG has been partially supported by the Australian Research Council (ARC) through
grant Galactic seismology: a new window on Milky Way's evolution (ID: DP220103384; CI: Bland-Hawthorn).
This work was supported by MCIN/AEI/10.13039/501100011033 and the European Union through the ERDF under coordinated grant PID2024-157964OB-C22 and by the Xunta de Galicia and the European Union through the ERDF Galicia 2021–2027 Programme under grants ED431B 2024/21, ED431B 2026/45 (CIM), and ED431G 2023/01 (CITIC).
YF acknowledges funding from the BELgian federal Science Policy Office (BELSPO) for the provision of financial support in the framework of the PRODEX Programme of the European Space Agency (ESA) under contract number 4000150963.
A.J. L. acknowledges in part funding by BELSPO - Policy for Science Program Contract No. P4S/251/Gaia-BRASS.
U.H. and A.J.K. acknowledge support from the Swedish National Space Agency (SNSA/Rymdstyrelsen).
H.Z. thanks Prof. Ji Yang at the Purple Mountain Observatory for his generous support, understanding, and encouragement during H.Z.'s postdoctoral fellowship. His support was instrumental in enabling H.Z. to successfully complete the work for Gaia DR3 and DR4.
\end{acknowledgements}
\bibliographystyle{aa} 
\bibliography{aa63310-26}

%
%
%
\begin{appendix}
\section{Scientific validation}
\label{Sect_ChemicalCartography}
\par We illustrate the capability of \gspspec\ to reproduce well known features of the Milky Way with two examples: the chemistry of the phase spiral and the distribution of massive stars. In the following, we assume a Galactocentric distance of the Sun of $R_{\odot}=8.249$~kpc \citep{PaperForR0}, a solar motion of $(U_\odot, V_\odot, W_\odot)=(9.5, 250.7, 8.56)$~km~$\rm s^{-1}$ \citep{Reid20, Gravity21}, and a circular velocity of the Local Standard of Rest of $V_{\odot}=238.45$~km~$\rm s^{-1}$ \citep{SchBinDeh2010}. Heliocentric distances were estimated from \gaia\ DR4 parallaxes \citep{Hernandez26} following the Bayesian framework of \citet{BailerJoneseDR3} for the ``geometric'' distances (see Sect.~\ref{Sect_astrometric}), and including the zero-point correction from \citet{Lindegren26}. The positions and velocities were computed following the methodology of  \citet{Palicio23a} for \gaia\ DR3.
\subsection{Phase spiral metallicity}
\par One of the most important discoveries to emerge from \gaia\ is an unexpected phase-space signature in the local stellar disc. Within a solar Galactic ring of 0.2~kpc width, \citet{antoja2018} detected a coherent spiral pattern in the phase plane spanned by $Z$ and $V_Z$, whose dependence on metallicity has been widely explored. \citet{BlandHawthorn2019} found that the ``inner'' arm of the spiral is prominent in younger, $\alpha$-poor, metal-rich stars, while the ``outer'' arm is strongest in metal-poor, $\alpha$-poor stars. The $\alpha$-rich (old, metal-poor) stars show almost no clear spiral. 
\gaia\ DR3 studies \citep{PVP_Chem_Cart, Antoja23} detect the phase spiral over a wide range of radii and note that encoding the phase spiral by \met\ simply reflects the known negative radial $\rm [Fe/H]$ gradient. \citet{alinder23} modelled the phase spiral across the outer disc and confirmed that it is carried by ordinary, metal-rich thin-disc stars, and that an asymmetry in vertical [M/H] (stars above plane tend to be more metal-rich) naturally arises from the phase spiral lifting metal-rich stars \citep[see ][]{alinder24}. Additionally, \citet{lin24} reported that the phase spiral is strongest in the cold, metal-rich thin disc and becomes weaker in the older, metal-poor population. 
\par Thus, the metallicity dependence of the phase spiral is a challenging quality test of the \gspspec\ parameters. First of all, the dependence is expected to be below 0.1 dex in a wide range of stellar temperatures and gravities, which implies a high level of accuracy and precision across the \gspspec\ catalogue. Secondly, it involves independent kinematical parameters, not taken into account in the \gspspec\ processing.
\par
\begin{figure}[!hptb]
    \centering
    \includegraphics[width=0.9\linewidth]{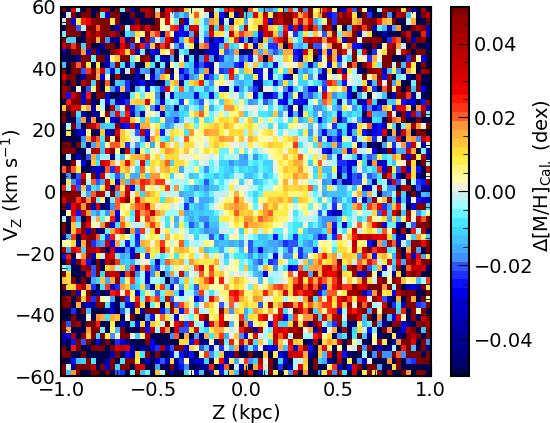}
    \caption{Distribution of the excess of calibrated metallicity, $\rm \Delta [M/H]_{Cal.}$, in the vertical phase space $V_Z$ vs. $Z$. The total number of represented stars is 11,543,516.}
    \label{fig_PhaseSpiralMetal}
\end{figure}

 In Fig. \ref{fig_PhaseSpiralMetal}, we represent the phase space $V_Z$--$Z$ of the GS sample of \gspspec\ stars selected at heliocentric distance $<1.2$~kpc, imposing a maximum relative parallax error of $0.2$, a Galactocentric radial velocity $|V_R|<60$~km~s$^{-1}$, and \texttt{vradM}$\neq$ 9. At each location in the phase space shown in Fig. \ref{fig_PhaseSpiralMetal}, we computed the excess of metallicity as the relative difference between the mean \met\ at ($Z$,$V_Z$) and that at ($\pm Z$,$\pm V_Z$). We clearly identify the arm of the phase spiral as a structure dominated by more metal-rich sources ($\rm \Delta [M/H]_{Cal.}> 0$~dex) compared to its neighbourhood, with an amplitude up to $\sim$0.05~dex, confirming the results from the literature. 
\subsection{Massive stars in spiral arms}
\begin{figure}[!htbp]
    \centering
    \includegraphics[width=0.85\linewidth]{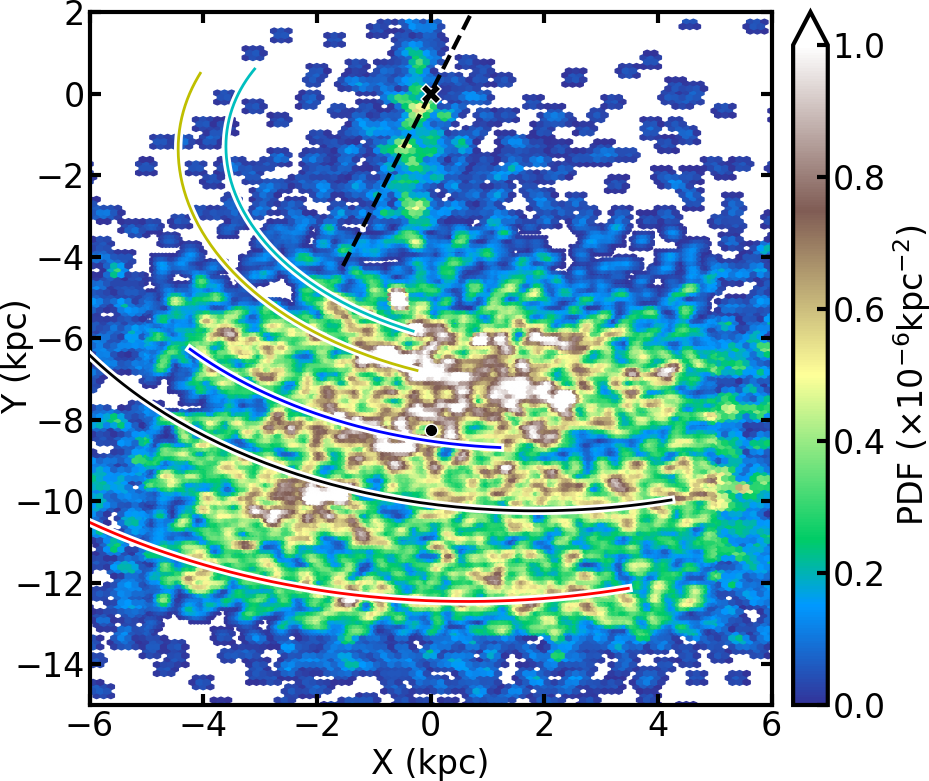}
    \caption{Spatial distribution of the \textnothing{massive sample}. Solid lines correspond to the model of the Scutum (cyan) arm from \citet{Reid14}, and those for Sagittarius (yellow), Local (blue), Perseus (black), and Outer (red) arms from \citet{Reid19}. Sun and Galactic Center positions are indicated by a solid circle and a cross symbol, respectively. The bar is denoted by the dashed black line. The map is normalised so that the integration over the shown region equals one. }
    \label{Fig_massivesample_spiral}
\end{figure}
\par Young populations are known to be good tracers of spiral arms, as they have not had enough time to migrate significantly from their birthplaces. Although \gspspec\ does not estimate stellar ages, we can select in the Kiel diagram a region predominantly populated by young objects, as done in \citet{PVP_Chem_Cart} for the so-called \textnothing{massive sample}. This \textnothing{massive sample}, with some modifications in each study, has been shown to be effective in tracing spiral arms \citep{Poggio22, Poggio26, Barbillon25}. We therefore applied the same definition of the \textnothing{massive sample} using \gaia\ DR4 \teff\ and \logg\ values, obtaining a subset of 137,000 stars.
\par The spatial distribution of the DR4 \textnothing{massive sample} is shown in Fig.~\ref{Fig_massivesample_spiral}, where, for the sake of visualisation, we smoothed the contribution of each source by applying an Epanechnikov kernel \citep{Epanechnikov69} with a bandwidth of 0.175~kpc. As can be seen, the highly populated regions (probability distribution function $\rm PDF \gtrsim 0.5 \times 10^{-6}\,kpc^{-2}$) in Fig.~\ref{Fig_massivesample_spiral} display arc-shaped distributions that suggest a connection with the spiral arms. To explore this hypothesis, we compared these structures with the spiral-arm models proposed by \citet{Reid14, Reid19}, based on maser observations (solid lines in Fig.~\ref{Fig_massivesample_spiral}). We found that our high-density regions (shown in white) show a better match with the updated parametrisation by \citet{Reid19}, except for the Scutum arm, whose extrapolation towards positive Galactic longitude agrees with our innermost high-density features.
\par Additionally, we identify an elongated structure with a moderate overdensity ($\rm PDF \sim 0.2{-}0.4 \times 10^{-6}\, \mathrm{kpc}^{-2}$) relative to its surroundings, which extends $\sim 4$~kpc from the Galactic Center in the direction of the Sun. This structure is likely associated with the Galactic bar despite its small orientation angle, since the blurring induced by large distance uncertainties tends to reduce the inferred orientation angle \citep{DrimmelPVP}, usually estimated in $\sim 20^{\circ}$ \citep[e.g.][]{Palicio18, Palicio20}.
\section{Literature validation}
\label{App_LitVal}
\begin{figure*}[phtb]
    \centering
    \includegraphics[width=0.93\linewidth]{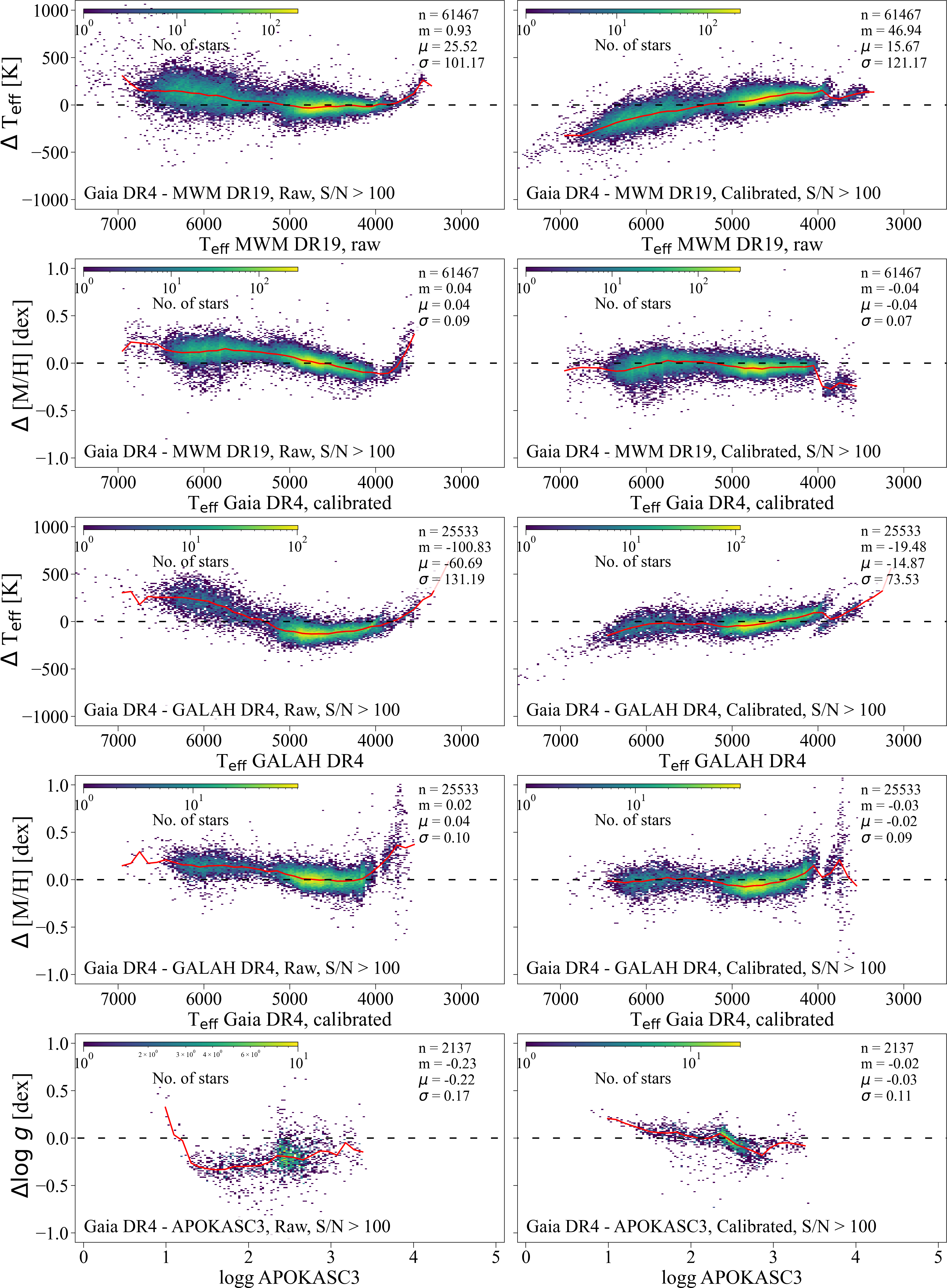}
    \caption{Comparison of \gspspec\ DR4 raw (left) and calibrated (right) parameters with literature values. The HQ sample was used in both cases, but we further imposed S/N$>$100. The solid red line represents the running median. Annotations indicate the number of stars ($n$), mean ($m$), median ($\mu$), and standard deviation ($\sigma$). Except for the comparison with raw temperatures from MWM DR19 (see main text for more details), calibrated values show clear improvement over the raw ones.}
    \label{Fig_LitVal}
\end{figure*}
\begin{figure*}[phtb]
    \centering
    \includegraphics[width=0.95\linewidth]{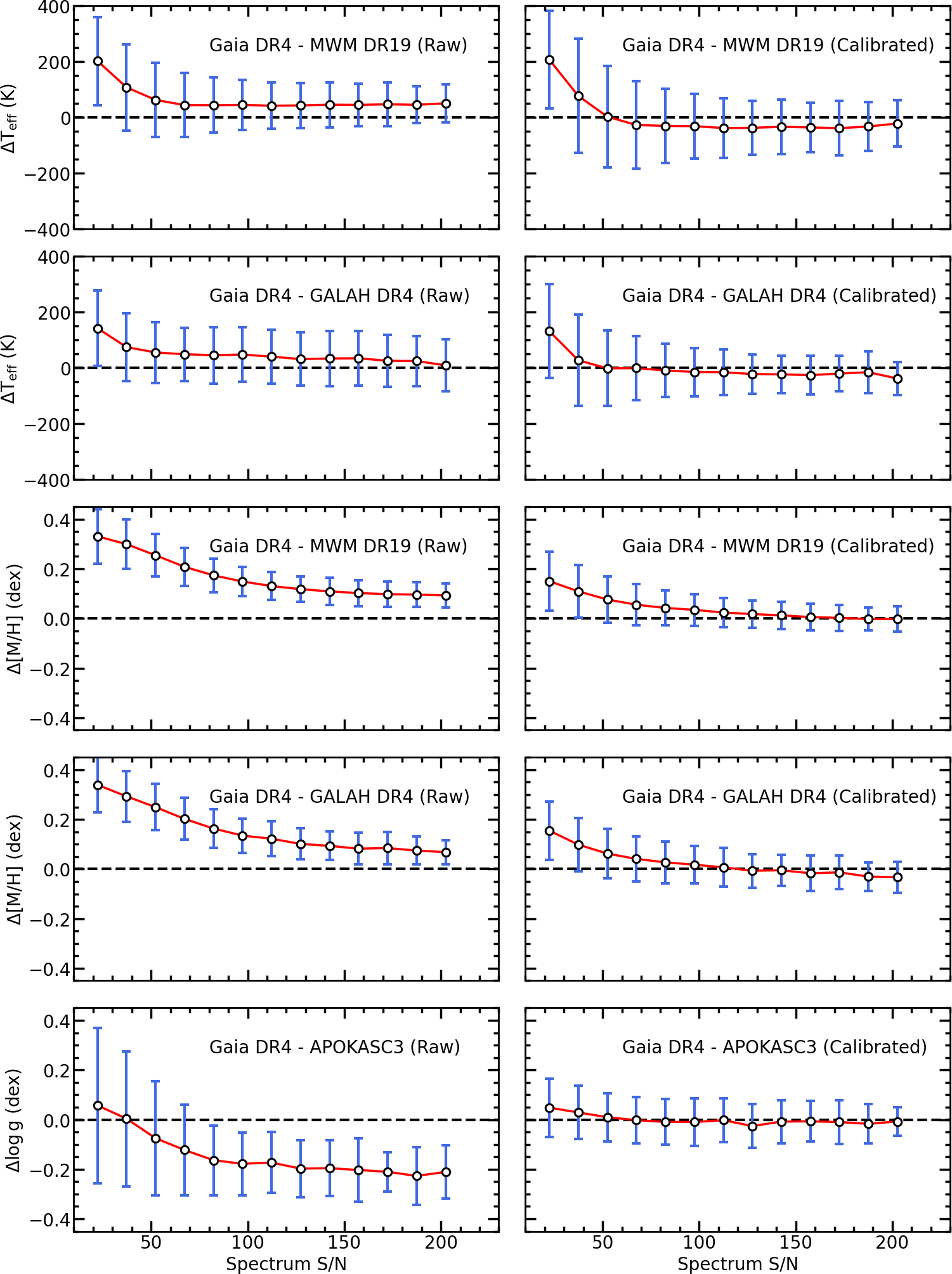}
    \caption{Discrepancy between \gspspec\ HQ parameters and the literature as a function of S/N. Computations of $\Delta$\teff\ and $\Delta$\met\ are restricted to the interval $T_{\rm eff}\in [5{,}000, 6{,}000]$~K, while no additional criterion for $\Delta \log g$ was imposed due to the low number of sources in common with APOKASC-3. The left (right) column refers to raw (calibrated) values. Open circles indicate median values, while error bars denote the median absolute deviation multiplied by 1.48.}
    \label{Fig_LitValSNR}
\end{figure*}
\par We validate the quality of \gspspec\ parameters by comparing them with raw estimates from Milky Way Mapper (hereafter, MWM) and GALAH DR4. Validation tests using other catalogues can be found in \citet{Soubiran26}, \citet{Heitier26}, and Sect. 16.4.4.1 in \citet{OnlineDocDR4}.
\par Figure \ref{Fig_LitVal} shows the main atmospheric parameters of our HQ sample compared to literature sources. We used the raw Milky Way Mapper (hereafter, MWM) DR19 temperatures for comparison (calibrated MWM DR19 temperature are only valid in a narrow parameter region), which explains the larger than expected differences of our calibrated \teff\ values compared to the MWM DR19 ones. A clearer improvement can be seen when our calibrated \teff\ values are compared to GALAH, the most notable difference is the smaller offset above 6000~K after the calibration. Here the average difference is only $-$15~K. The agreement of metallicity compared to MWM and GALAH values is very good, the slight temperature trend is removed after the calibration, while the resulting small offsets (0.02 $-$ 0.04 dex) are within our uncertainty estimates. Finally, surface gravities show much better agreement compared to asteroseismic \logg\ values from the APOKASC-3 catalogue \citep{Pinsonneault25}, as the relatively large systematic offset of $-$0.22 dex improves to $-$0.03 dex after the calibration.
\par Figure \ref{Fig_LitValSNR} shows the variation of the bias as a function of S/N for the stars in the HQ sample. For $\Delta T_{\rm eff}$ and $\Delta [M/H]$, we focus on sources with $5{,}000\leq T_{\rm eff} < 6{,}000$~K, whereas no additional selection criteria are applied to $\Delta \log g$ due to the small number of objects in common with APOKASC-3. As can be seen, $\Delta T_{\rm eff}$ decreases with increasing S/N up to $\rm S/N\sim 50$, above which it levels off around zero. For metallicity, however, a higher S/N ($\sim$ 100) is required for the bias to settle. Finally, $\Delta \log g$ shows a weaker dependence on S/N after calibration, remaining nearly constant for $\rm S/N\gtrsim 50$, compared with $\rm S/N\gtrsim 100$ in the uncalibrated case.
\section{Computation of Mahalanobis distance}
\label{Sect_App_Mahalanobis}
\par As mentioned in Sect. \ref{Sect_Flags_Paramflags}, sources whose \logg\, values are calibrated using the asteroseismology-based correction (Sect. \ref{Sect_asteroseismic}) have \texttt{loggCalibFlag} $\in [2, 3, 4]$. The specific value of this flag is determined by the Mahalanobis distance \citep{Mahalanobis1936} computed in the 5D space spanned by $\overrightarrow{v}$=(\logg, \met, $G$, \teff, $\log_{10}L$)$^T$. This distance can be interpreted as the separation between the vector $\overrightarrow{v}$, associated with the star, and the centroid of the training sample taking into account the dispersions and correlations of the latter. Mathematically, this Mahalanobis distance is computed as
\begin{equation}
    \label{Eq_def_Mahalanobis}
    D^2 = (\overrightarrow{v}-\overrightarrow{v}_{C})^T \Sigma^{-1} (\overrightarrow{v}-\overrightarrow{v}_{C}),
\end{equation}
where $\overrightarrow{v}_{C}$ and $\Sigma$ are the mean vector and covariance matrix of the training sample, both pre-computed before its implementation in the \gspspec\ pipeline. Their numeric values are
\begin{equation}
\label{Eq_Numeric_mahala}
\begin{aligned}
\overrightarrow{v}_{C} & =
\begin{pmatrix}
2.26293812 \\
-0.0760986203 \\
10.2150618 \\
4625.50996 \\
1.70125618
\end{pmatrix} & & \\
(\Sigma^{-1})_{00} &= 162.057851 \ \ & \ \ (\Sigma^{-1})_{01} &= -56.5496463 \\
(\Sigma^{-1})_{02} &= -0.593034178 \ \ & \ \ (\Sigma^{-1})_{03} &= -0.18208473 \\
(\Sigma^{-1})_{04} &= 100.29521 \ \ & \ \ (\Sigma^{-1})_{11} &= 55.5999521 \\
(\Sigma^{-1})_{12} &= 1.02812473 \ \ & \ \ (\Sigma^{-1})_{13} &= 0.0955916426 \\
(\Sigma^{-1})_{14} &= -44.3163 \ \ & \ \ (\Sigma^{-1})_{22} &= 0.876516783 \\
(\Sigma^{-1})_{23} &= 0.00169367918 \ \ & \ \ (\Sigma^{-1})_{24} &= 0.570595316 \\
(\Sigma^{-1})_{33} &= 0.000286641058 \ \ & \ \ (\Sigma^{-1})_{34} &= -0.151412867 \\
(\Sigma^{-1})_{44} &= 232.447614,
\end{aligned}
\end{equation}
where the symmetry of $\Sigma^{-1}$ determines the non-included terms.
\par Depending on the value of $D$, we set \texttt{loggCalibFlag}=2 ($D<5.13$),  \texttt{loggCalibFlag}=3 ( $5.13\leq D < 7.13$), and \texttt{loggCalibFlag}=4 ($D\geq 7.13$). Other values of \texttt{loggCalibFlag} not associated with the asteroseismic correction can be found in Table \ref{tab_cond_calibflag}.
\section{Quality selection samples and ADQL queries}
\label{Sect_App_QSamples}
\par Throughout this work, we have imposed a series of quality selection criteria to exclude poor estimates of the \gspspec\ output. These constitute an updated version of the \textnothing{General} (GS), \textnothing{Medium Quality} (MQ), and \textnothing{High Quality} (HQ) samples described in Appendix B of \citet{PVP_Chem_Cart}, but using the calibrated values instead of the uncalibrated ones. Since new flags have been introduced for \gaia\ DR4 (Sect.~\ref{Sect_flags}), while others have been deprecated, we have revised the definition of these samples to account for these new quality indicators.
\par For the \textnothing{General Sample} (32,130,497 stars), we imposed
\begin{equation}
\label{Eq_Cond_GS}
\begin{aligned}
\mathrm{GS}\ & \mathrm{condition} = (\mathrm{[M/H]_{Cal}}\leq 0.75~\mathrm{dex}) \ \mathrm{and}\ \\
\ & \ \left\lbrace(\log g_{Cal} \geq 3.6)\ \mathrm{or}\ \right. (T_\mathrm{eff,Cal} \geq 4{,}150~\mathrm{K})\ \mathrm{or}\ \\
\ & \ \left.[(\log g_{Cal} \leq 2.4)\ \mathrm{and}\ (T_\mathrm{eff,Cal} \geq 3{,}800~\mathrm{K})]\right\rbrace,
\end{aligned}
\end{equation}
where the initial condition in \met\ has been incorporated to filter out unrealistic estimation of metallicities. This selection criteria is refined by the \textnothing{Medium Quality} sample (9,503,176 stars), in which
\begin{equation}
\label{Eq_Cond_MQ}
\begin{aligned}
\mathrm{MQ}\ & \mathrm{condition} = (\mathrm{GS\ condition}) \ \mathrm{and}\  (T_\mathrm{eff,Cal}>3{,}500~\mathrm{K}) \ \mathrm{and}\ \\
\ & \  (\log g_{Cal}>0) \ \mathrm{and}\  (\log g_{Cal}<5) \ \mathrm{and}\ \ (T_\mathrm{eff,CalError}<375~\mathrm{K})\\
\ & \   \ \mathrm{and}\  (\log g_{CalError}<0.5) \ \mathrm{and}\ \ ([M/H]_{CalError}<0.25)\\
\ & \   \ \mathrm{and}\  \big((T_\mathrm{eff,Cal}\geq3{,}800~\mathrm{K}) \ \mathrm{or}\ (\log g_{Cal}\leq3.5)\big)\\
\ & \   \ \mathrm{and}\  \big((T_\mathrm{eff,Cal}\geq4,150~\mathrm{K})\  \mathrm{or}\ (\log g_{Cal}\leq2.4)\ \mathrm{or}\ \\
\ & \  (\log g_{Cal}\geq3.6)\big) \ \mathrm{and}\  (((vbroadT<2) \ \mathrm{and}\ \\
\ & \  (vbroadG<2) \ \mathrm{and}\  (vbroadM<2) \ \mathrm{and}\ \\
\ & \  (S/N<15)) \ \mathrm{or}\  (S/N\geq 15)) \ \mathrm{and}\  (vradT<2)\\
\ & \  \ \mathrm{and}\  (vradG<2) \ \mathrm{and}\  (vradM<2) \ \mathrm{and}\ \ (fluxNoise<4) \\
\ & \ \mathrm{and}\ \ \  (extrapol<3) \ \mathrm{and}\  (Mflag<3).
\end{aligned}
\end{equation}
\par Finally, imposing even more restrictive conditions we obtain the \textnothing{High Quality} subset (4,674,293 stars):
\begin{equation}
\label{Eq_Cond_HQ}
\begin{aligned}
\mathrm{HQ}\ & \mathrm{condition} = (\mathrm{MQ\ condition}) \ \mathrm{and}\ \\
\ & \ ( ( ((vbroadT+vbroadG+vbroadM)==0) \\
\ & \ \mathrm{and}\ (S/N<15))  \ \mathrm{or}\   (S/N\geq 15) ) \ \\
\ & \ \mathrm{and}\ (vradT==0) \ \mathrm{and}\  (vradG==0)\\
\ & \ \mathrm{and}\ (vradM==0) \ \mathrm{and}\  (fluxNoise==0) \\ 
\ & \ \mathrm{and}\ (extrapol<3) \ \mathrm{and}\  (Mflag<3) \ \\
\ & \ \mathrm{and}\  (NegFlux==0) \ \mathrm{and}\  (nanFlux==0) \\
\ & \ \mathrm{and}\  (emission==0) \ \mathrm{and}\  (nullFluxErr==0).
\end{aligned}
\end{equation}
\lstset{language=SQL}
\begin{lstlisting}[caption={Example of \texttt{ADQL} query for selecting the General Sample.},captionpos=b]
select source_id from gaiadr4.ap_rvs
where (mh_gspspec_calib<=0.75) AND ((logg_gspspec_calib>=3.6) OR (teff_gspspec_calib>=4150) OR ((logg_gspspec_calib<= 2.4) AND (teff_gspspec_calib>=3800 )))
\end{lstlisting}
\lstset{language=SQL}
\begin{lstlisting}[caption={Example of \texttt{ADQL} query for selecting the transit parametrisation within the IS defined in \ref{fnn2_IS_inL}.},captionpos=b]
select transit_id
from gaiadr4.ap_rvs_epoch
where ((logg_gspspec+49.5)/14 < LOG10(teff_gspspec))
and (LOG10(teff_gspspec)<=(logg_gspspec+52.25)/14)
\end{lstlisting}
\section{ANN results}
\label{Sect_App_ANN}
\begin{figure*}[!h]
        \centering
        \includegraphics[width=.90\linewidth]{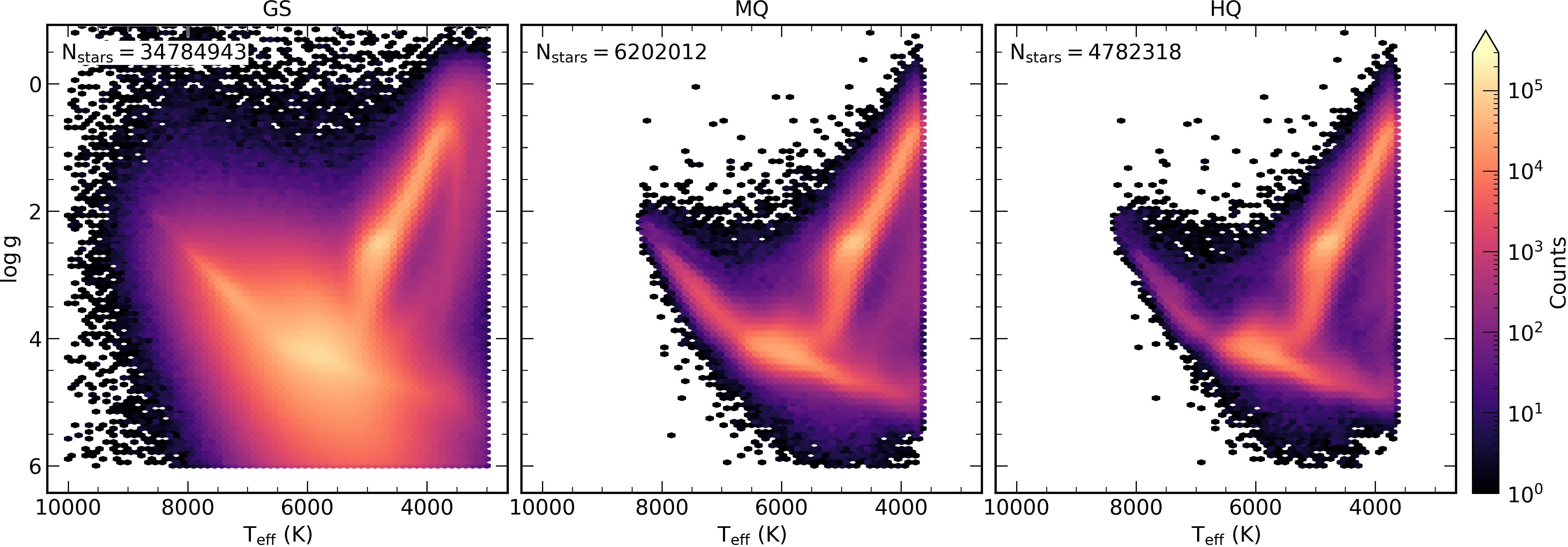}
        \caption[Kiel diagram of GSP-Spec ANN atmospheric parameters]{Similar to Fig.~\ref{Fig_QS_Kiel_diagrams} but for ANN parametrisation.}
        \label{Fig_gspspec_ann_result_Kiel}
\end{figure*}
\par To visualise the ANN parametrisation, we represent in Fig.~\ref{Fig_gspspec_ann_result_Kiel} the distribution of sources in the Kiel diagram using the GSP-Spec ANN \teff\ and \logg\ for the quality samples: (i) the General Sample (GS) includes all stars for which the four atmospheric parameters are available. (ii) The Medium Quality (MQ) sample is defined by imposing \texttt{flags\_gspspec\_ann}$\neq 9$. For ANN, this MQ selection imposes Eq.~\ref{Eq_Cond_MQ} but excluding the condition on \texttt{Mflag}. (iii) The ANN High Quality (HQ) selection further imposes $v_{\rm broad}<15$, \,km\,s$^{-1}$.
\par The GS sample, though with relatively large dispersion, is able to trace the main stellar evolutionary sequences. We can identify the main sequence, the main-sequence turn-off, and the Red Clump, demonstrating that the ANN reproduces the expected global structure of the Kiel diagram despite the increased scatter. Such scatter is a consequence of the wide range of spectral qualities and the intrinsic systematic effects expected from a data-driven model trained on real observational data.
\par The MQ filtering substantially reduces the dispersion observed in the GS sample while preserving the main stellar evolutionary features. Similarly, the use of HQ sample further improves the definition of the stellar sequences and provides a high-quality subset in which the systematic effects are largely mitigated. A systematic trend is observed at the hot regime (\teff\ $>$~7,000~K) of the Kiel diagram in both samples, where the estimated \logg\ decreases as \teff\ increases. This trend is not expected from stellar evolution, and is likely related to the under-representation of the high-temperature regime --compared to other regions of the parameter space-- in the training dataset of ANN, limiting the ability of the ANN to model the hot regime. As a consequence, the observed trend might reflect a training-set effect rather than a physical property of the stars. To ensure a correct astrophysical interpretation, the atmospheric parameters derived  by ANN for hot sources should be interpreted with caution and compared with those provided by other 
modules specifically designed for hot stars, such as ESP-HS \citep{Creevey26}.
\begin{figure}[h]
        \centering
        \includegraphics[width=0.98\linewidth]{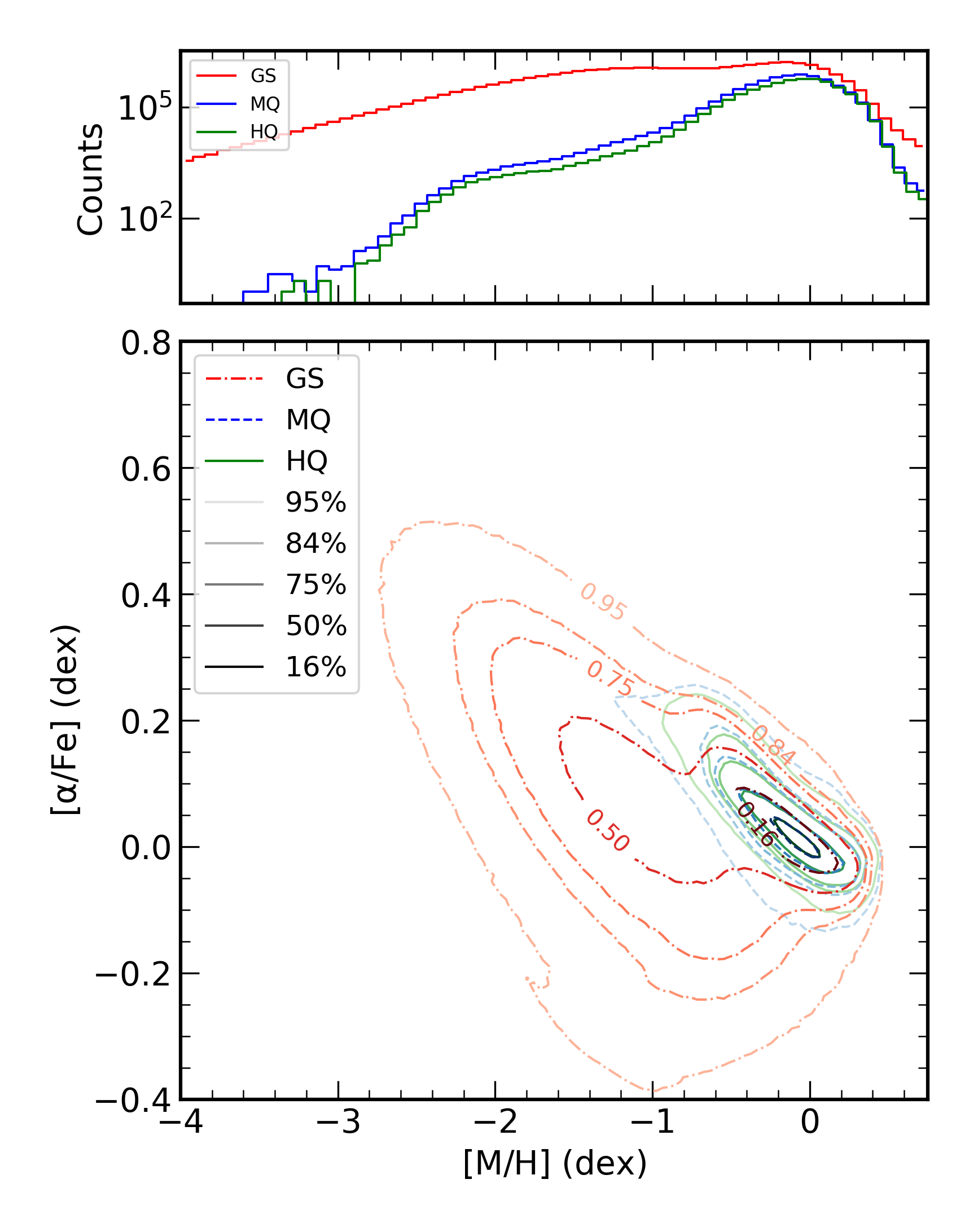}
        \caption[Distribution of the GSP-Spec ANN input sample in the chemical space]{Similar to Fig.~\ref{Fig_Tinsley_QSamples} but for ANN parameters.}
        \label{Fig_gspspec_ann_result_MDF_Tinsley}
\end{figure}
\par We complement the analysis of the GSP-Spec ANN atmospheric parameters by examining the distribution of its chemical parameters, $[{\rm M/H}]$ and $[\alpha/{\rm Fe}]$. Figure~\ref{Fig_gspspec_ann_result_MDF_Tinsley} shows the MDF and the \alphafe\ versus \met\ diagram for the GS, MQ, and HQ samples. The ANN results show an MDF peaking at slightly subsolar metallicities. Consistently, the highest-density regions in the chemical plane are concentrated at low \alphafe\ and slightly subsolar \met. This distribution is compatible with the chemical properties of the thin-disc population, although its peak is slightly displaced from the solar-abundance locus.
\section{Additional tables and figures}
\begin{table}[!h]
\caption{Broadening velocity ranges adopted in \gspspec/DR4.}
\centering
\begin{tabular}{|c|c|c|c|c|}
\hline
Grid & $\rm v_{broad}$ & S/N & Measured & $\rm N_{spectra}$ \\
label & (km/s) & & \vbroad\ & (\%) \\
\hline
A & 0 & $\rm <15$ & All&  63.5\\
B & 7 & $\rm \geq 15\ $ & $\rm (4.5\leq v_{broad} < 9)$ or NaN& 21.2 \\
C & 11 & $\rm \geq 15\ $ & $\rm 9\leq v_{broad} < 14$& 8.7 \\
D & 16 & $\rm \geq 15\ $ & $\rm 14\leq v_{broad} < 20$& 2.8 \\
E & 24 & $\rm \geq 15\ $ & $\rm 20\leq v_{broad} < 30$& 1.3\\
F & 37 & $\rm \geq 15\ $ & $\rm 30\leq v_{broad} < 50$& 0.7 \\
G & 65 & $\rm \geq 15\ $ & $\rm v_{broad}\geq 50$&  1.8\\
\hline
\end{tabular}
\tablefoot{$\rm v_{broad}$ values adopted for the convolution of the synthetic grids are given in the second column. Practically, the reference spectra were convolved by a rotational profile, adopting $Vsini=v_{\rm broad}$ and assuming that rotation dominates other broadening mechanisms. The ranges of S/N and measured \vbroad\ for each grid are indicated in the third and fourth columns, respectively. The last column indicates the percentage of stars analysed with each grid.}
\label{tab_vbroad_intervals}
\end{table}
\begin{table}[!h]
    \centering
    \caption{Minimum S/N per element required for the determination of the chemical abundances.}
    \begin{tabular}{|cc|cc|cc|}
        \hline
        Elt. & $\rm (S/N)_{min}$  & Elt. & $\rm (S/N)_{min}$  & Elt. & $\rm (S/N)_{min}$ \\ \hline
        N & 40 & Cl & 40 & Ni & 40\\
        Na & 40 & K & 40 & Sr & 40\\
        Mg & 40 & Ca & 20 & Zr & 30\\
        Al & 40 & Ti & 30 & Ce & 30\\
        Si & 50 & Cr & 40 & Nd & 40\\
        P & 40 & Fe & 20 & Sm & 40\\
        S & 50 & FeII & 30 & Hf & 40\\ 
        \hline
    \end{tabular}
    \label{tab_abund_snrmin}
\end{table}
\begin{table}[phtb]
    \centering
    \caption{Atomic lines adopted by GSP-spec for the chemical abundance determinations.}
    \begin{tabular}{cccccc}
Elt. & $\lambda$ & $\lambda_{ab}^{-}$ & $\lambda_{ab}^{+}$ & $\lambda_{norm.}^{-}$ & $\lambda_{norm.}^{+}$\\
\hline
N \textsc{I} & 863.161 & 863.071 & 863.281 & 862.891 & 863.371 \\
N \textsc{I} & 868.579 & 868.489 & 868.699 & 868.309 & 868.939 \\
Na \textsc{I} & 865.231 & 865.205 & 865.307 & 864.871 & 865.441 \\
Mg \textsc{I} & 847.602 & 847.512 & 847.692 & 847.212 & 847.812 \\
Al  \textsc{II}& 864.307 & 864.217 & 864.397 & 863.947 & 864.517 \\
Si \textsc{I} & 853.851 & 853.731 & 853.941 & 853.371 & 854.961 \\
Si \textsc{I} & 855.916 & 855.856 & 856.036 & 855.376 & 856.156 \\
Si \textsc{I} & 868.872 & 868.782 & 868.992 & 868.602 & 869.232 \\
P  \textsc{I}& 867.561 & 867.471 & 867.651 & 867.201 & 867.771 \\
S \textsc{I} & 867.258 & 866.988 & 867.378 & 866.898 & 867.998 \\
S \textsc{I} & 869.701 & 869.551 & 869.821 & 869.281 & 869.971 \\
Cl \textsc{I} & 857.76 & 857.67 & 857.85 & 857.4 & 857.97 \\
Cl \textsc{I} & 858.834 & 858.744 & 858.924 & 858.474 & 859.044 \\
K \textsc{I} & 850.577 & 850.487 & 850.667 & 850.217 & 850.787 \\
K \textsc{I} & 850.744 & 850.654 & 850.834 & 850.384 & 850.954 \\
Ca \textsc{II} & 849.856 & 849.706 & 849.976 & 849.586 & 850.276 \\
Ca \textsc{II} & 850.216 & 850.156 & 850.276 & 849.886 & 850.306 \\
Ca \textsc{II} & 854.264 & 854.114 & 854.384 & 853.544 & 854.864 \\
Ca \textsc{II} & 854.624 & 854.564 & 854.744 & 854.294 & 854.804 \\
Ca \textsc{I} & 863.631 & 863.511 & 863.691 & 863.361 & 863.931 \\
Ca \textsc{II} & 866.272 & 866.152 & 866.332 & 866.002 & 866.572 \\
Ca \textsc{II} & 866.632 & 866.512 & 866.692 & 866.302 & 866.782 \\
Ti \textsc{I} & 852.069 & 851.979 & 852.129 & 851.799 & 852.249 \\
Ti \textsc{I} & 857.209 & 857.119 & 857.269 & 856.999 & 857.359 \\
Ti \textsc{I} & 869.472 & 869.382 & 869.562 & 869.292 & 869.832 \\
Cr \textsc{I} & 855.118 & 855.058 & 855.208 & 854.878 & 855.478 \\
Cr \textsc{I} & 864.567 & 864.447 & 864.627 & 864.207 & 864.867 \\
Fe \textsc{I} & 848.296 & 848.206 & 848.446 & 847.666 & 848.896 \\
Fe \textsc{I} & 851.641 & 851.551 & 851.851 & 851.281 & 852.001 \\
Fe \textsc{I} & 852.901 & 852.691 & 853.081 & 852.481 & 853.321 \\
Fe \textsc{I} & 857.416 & 857.296 & 857.506 & 856.876 & 858.166 \\
Fe \textsc{I} & 858.462 & 858.312 & 858.612 & 858.132 & 858.762 \\
Fe \textsc{I} & 862.397 & 862.277 & 862.517 & 862.127 & 862.697 \\
Fe \textsc{I} & 867.713 & 867.593 & 867.863 & 867.443 & 868.013 \\
Fe \textsc{I} & 869.101 & 868.891 & 869.191 & 868.441 & 869.821 \\
Fe \textsc{II} & 858.794 & 858.764 & 858.824 & 858.254 & 859.274 \\
Ni \textsc{I} & 863.937 & 863.847 & 864.027 & 863.697 & 864.147 \\
Sr \textsc{II}& 850.834 & 850.744 & 850.924 & 850.474 & 851.044 \\
Sr \textsc{II} & 869.168 & 869.078 & 869.258 & 868.808 & 869.378 \\
Zr \textsc{II} & 852.748 & 852.658 & 852.838 & 852.388 & 853.018 \\
Ce \textsc{II} & 851.375 & 851.285 & 851.465 & 851.015 & 851.555 \\
Nd \textsc{II} & 859.389 & 859.299 & 859.479 & 859.209 & 859.689 \\
Sm \textsc{II}& 847.588 & 847.498 & 847.678 & 847.228 & 847.798 \\
Sm \textsc{II}& 848.834 & 848.744 & 848.924 & 848.474 & 849.044 \\
Sm \textsc{II}& 851.325 & 851.235 & 851.415 & 850.965 & 851.535 \\
Sm \textsc{II}& 855.436 & 855.346 & 855.526 & 855.076 & 855.646 \\
Sm \textsc{II}& 861.941 & 861.851 & 862.031 & 861.581 & 862.151 \\
Sm \textsc{II}& 863.527 & 863.437 & 863.617 & 863.167 & 863.737 \\
Sm \textsc{II}& 865.337 & 865.247 & 865.427 & 864.977 & 865.547 \\
Sm \textsc{II}& 868.028 & 867.938 & 868.118 & 867.668 & 868.238 \\
Hf \textsc{I} & 854.878 & 854.788 & 854.968 & 854.518 & 855.088 \\
\hline
    \end{tabular}
\tablefoot{Element name and central wavelength, in Angstroms, are indicated in the first and second columns, respectively. Wavelength range of the abundance determination windows is summarised in the third and fourth columns. Last two columns contain the wavelength domain of the second normalisation window.}
    \label{tab_line_list}
\end{table}
\begin{table*}[h]
    \caption{\gspspec\ parameter flags.}
    \centering
    \begin{tabular}{|c|c|l|l|}
\hline
{\bf \textnothing{Flag}} & {\bf \textnothing{Flag}} & {\bf ~~~~~~~~~~~~~~~~~~~~~~~~\textnothing{Flag} } & {\bf ~~~Possible }\\
{\bf index} & {\bf name} & {\bf ~~~~~~~~~~~~~~~~~~~ description} & {\bf ~~~~values}\\
\hline
0 & \bf \texttt{vbroadT} & $vbroad$ induced bias in \teff\ & 0,1,2,9 \\
\hline                                                                  
1 & \bf \texttt{vbroadG} & $vbroad$ induced bias in \logg\ & 0,1,2,9 \\
\hline                                                                  
2 & \bf \texttt{vbroadM} & $vbroad$ induced bias in \met\ & 0,1,2,9 \\
\hline                                                                  
3 & \bf \texttt{vradT} & \Vrad\ error induced bias in \teff\ & 0,1,2,9 \\
\hline                                                                  
4 & \bf \texttt{vradG} & \Vrad\ error induced bias in \logg\ & 0,1,2,9 \\
\hline                                                                  
5 & \bf \texttt{vradM} & \Vrad\ error induced bias in \met\ & 0,1,2,9 \\
\hline                                                                  
6 & \bf \texttt{fluxNoise} & Flux noise induced uncertainties & 0,1,2,3,4,5,9 \\
\hline                                                                  
7 & \bf \texttt{extrapol} & Extrapolation level of the parametrisation & 0,1,2,3,4,9 \\
\hline                                                                  
8 & \bf \texttt{negFlux} & Negative flux $wlp$ & 0,1,9 \\
\hline                                                                  
9 & \bf \texttt{nanFlux} & NaN flux $wlp$ & 0,9 \\
\hline                                                                  
10 & \bf \texttt{emission} & Emission line detected by CU6 & 0,9 \\
\hline                                                                  
11 & \bf \texttt{nullFluxErr} & Null uncertainties $wlp$ & 0,9 \\
\hline                                                                  
12 & \bf \texttt{validVbroad} & Valid \vbroad\ & 0,1,9 \\
\hline                                                                  
13 & \bf \texttt{variabilityFlag} & Variability of the source provided by CU6 & 0,1 \\
\hline          
14 & \bf \texttt{Mflag} & Indication of the maximum flux of the input spectrum & 0,1,2,3 \\
\hline                                                                  
15 & \bf \texttt{loggCalibFlag} & Calibration method used for \logg\ & 0,1,2,3,4 \\
\hline
\end{tabular}
\tablefoot{First column indicates position in the string chain of integers, adopting a zero-based indexing for a more direct implementation in ADQL queries and \textsc{Python} language. \textnothing{Flag} names and descriptions are detailed in the second and third columns, respectively, while the last column lists the possible values of each \textnothing{flag}. } 
\label{tab_parameter_flags}
\end{table*}
\begin{table*}[h]
    \caption{\gspspec\ chemical abundance \textnothing{flags}.}
    \centering
    \begin{tabular}{|c|c|l|c|c|l|}
\hline
{\bf \textnothing{Flag}} & {\bf \textnothing{Flag}} & {\bf ~~~~~~~~~~~~~~~~~~~~~~~~\textnothing{Flag} } & {\bf \textnothing{Flag}} & {\bf \textnothing{Flag}} & {\bf ~~~~~~~~~~~~~~~~~~~~~~~~\textnothing{Flag} }\\
{\bf index} & {\bf name} & {\bf ~~~~~~~~~~~~~~~~~~~ description} & {\bf index} & {\bf name} & {\bf ~~~~~~~~~~~~~~~~~~~ description} \\
\hline                                          
16 &\bf \texttt{NUpLim}  & Nitrogen abundance upper limit &
17 &\bf \texttt{NUncer} & Nitrogen abund. uncertainty quality\\
\hline                                                                  
18 &\bf \texttt{MgUpLim} & Magnesium abundance upper limit & 
19 &\bf \texttt{MgUncer} & Magnesium abund. uncert. quality\\
\hline                                                                  
20 &\bf \texttt{SiUpLim} & Silicon abundance upper limit & 
21 &\bf \texttt{SiUncer} & Silicon abund. uncertainty quality\\
\hline                                                                  
22 &\bf \texttt{SUpLim} & Sulphur abundance upper limit &
23 &\bf \texttt{SUncer} & Sulphur abund. uncertainty quality\\
\hline                                                                  
24 &\bf \texttt{CaUpLim} & Calcium abundance upper limit &
25 &\bf \texttt{CaUncer} & Calcium abund. uncertainty quality\\
\hline                                                                  
26 &\bf \texttt{TiUpLim} & Titanium abundance upper limit &
27 &\bf \texttt{TiUncer} & Titanium abund. uncertainty quality\\
\hline                                                                  
28 &\bf \texttt{CrUpLim} & Chromium abundance upper limit &
29 &\bf \texttt{CrUncer} & Chromium abund. uncert. quality\\
\hline                                                                  
30 &\bf \texttt{FeUpLim} & Neutral iron abundance upper limit &
31 &\bf \texttt{FeUncer} & Neutral iron abund. uncert. quality\\
\hline                                                                  
32 &\bf \texttt{FeIIUpLim} & Ionised iron abundance upper limit &
33 &\bf \texttt{FeIIUncer} & Ionised iron abund. uncert. quality\\
\hline                                                                  
34 &\bf \texttt{NiUpLim} & Nickel abundance upper limit &
35 &\bf \texttt{NiUncer} & Nickel abund. uncertainty quality \\
\hline                                                                  
36 &\bf \texttt{ZrUpLim} & Zirconium abundance upper limit & 
37 &\bf \texttt{ZrUncer} & Zirconium abund. uncertainty quality \\
\hline                                                                  
38 &\bf \texttt{CeUpLim} & Cerium abundance upper limit &
39 &\bf \texttt{CeUncer} & Cerium abund. uncertainty quality\\
\hline                                                                  
40 &\bf \texttt{NdUpLim} & Neodymium abundance upper limit &
41 &\bf \texttt{NdUncer} & Neodymium abund. uncert. quality\\
\hline                                                                  
42 &\bf \texttt{AlUpLim} & Aluminium abundance upper limit &
43 &\bf \texttt{AlUncer} & Aluminium abund. uncert. quality \\
\hline                                                                  
44 &\bf \texttt{ClUpLim} & Chlorine abundance upper limit &
45 &\bf \texttt{ClUncer} & Chlorine abund. uncertainty quality \\
\hline                                                                  
46 &\bf \texttt{HfUpLim} & Hafnium abundance upper limit &
47 &\bf \texttt{HfUncer} & Hafnium abund. uncertainty quality\\
\hline                                                                  
48 &\bf \texttt{KUpLim} & Potassium abundance upper limit &
49 &\bf \texttt{KUncer} & Potassium abund. uncertainty quality\\
\hline                                                                  
50 &\bf \texttt{NaUpLim} & Sodium abundance upper limit &
51 &\bf \texttt{NaUncer} & Sodium abund. uncertainty quality \\
\hline                                                                  
52 &\bf \texttt{PUpLim} & Phosphorous abundance upper limit &
53 &\bf \texttt{PUncer} & Phosphorous abund. uncert. quality\\
\hline                                                                  
54 &\bf \texttt{SrUpLim} & Strontium abundance upper limit &
55 &\bf \texttt{SrUncer} & Strontium abund. uncertainty quality\\
\hline                                                                  
56 &\bf \texttt{SmUpLim} & Samarium abundance upper limit &
57 &\bf \texttt{SmUncer} & Samarium abund. uncertainty quality\\
\hline
\end{tabular}
\tablefoot{ First and fourth columns indicate position in the string chain of integers, continuing from Table \ref{tab_parameter_flags}. \textnothing{Flag} names and descriptions are detailed in the second and third (fifth and sixth) columns, respectively. The possible values of all of these \textnothing{flags} are 0, 1, 2, and 9.} 
\label{tab_abundance_flags}
\end{table*}
\begin{table}[!h]
    \centering
    \caption{Conditions for the different values of the \texttt{extrapol} flag.}
    \begin{tabular}{|c|c|}
\hline
{\bf Condition} & {\bf \textnothing{Flag} value,}  \\
{\bf Extrapol}  & {\bf filter, and percentage}  \\
\hline
        &        \\
$\rm \log \chi^2 = NaN$ and &   Flag 9 \\
$\rm \left(T_{eff} \notin [2500, 15000]~K \right.$ or & Filter all\\
$\rm \left.\log g \notin [-1.0, 6.0] \right)$  & (0.523\%) \\
        &        \\
\hline
        &        \\
$\rm \log \chi^2 = NaN$ and &    \\
$\rm \left(T_{eff} \in [2500, 15000]~K \right)$ and & Flag 4\\
$\rm \left(\log g \in [-1.0, 6.0] \right)$ and & Filter \met, $\rm [X/Fe]$ \\
$\rm \left([M/H]\notin [-6.0, 1.5]~dex \right)$ & (0.002\%)\\
        &        \\
\hline  
        &        \\
$\rm \log \chi^2 = NaN$ and &    \\
$\rm \left(T_{eff} \in [2500, 15000]~K \right)$ and & Flag 3\\
$\rm \left(\log g \in [-1.0, 6.0] \right)$ and & Filter $\rm [X/Fe]$\\
$\rm \left([M/H]\in [-6.0, 1.5]~dex \right)$ and & (0.132\%)\\
$\rm \left|[\alpha/Fe]-[\alpha/Fe]_{MW}\right|> 0.8~dex$ & \\
        &        \\
\hline          
        &        \\
$\rm \log \chi^2 = NaN$ and &    \\
$\rm \left(T_{eff} \in [2500, 15000]~K \right)$ and & \\
$\rm \left(\log g \in [-1.0, 6.0] \right)$ and & Flag 2\\
$\rm \left([M/H]\in [-6.0, 1.5]~dex \right)$ and & (10.435\%) \\
$\rm \left|[\alpha/Fe]-[\alpha/Fe]_{MW}\right|\leq 0.8~dex$ & \\
        &        \\
\hline
        &        \\
$\rm \log \chi^2 \neq NaN$ and&  \\
$\rm \left(T_{eff} \notin [3500, 12000]~K \right.$ or & \\
$\rm \log g \notin [1.0, 4.75] $ or & Flag 1\\
$\rm [M/H]\notin [-3.0, 0.75]~dex $ or & (26.554\%) \\
$\rm \left.\left|[\alpha/Fe]-[\alpha/Fe]_{MW}\right|> 0.35~dex\right)$ & \\
        &        \\
\hline  
        &        \\
$\rm \log \chi^2 \neq NaN$ and &         \\
$\rm \left(T_{eff} \in [3500, 12000]~K \right)$ and & \\
$\rm \left(\log g \in [1.0, 4.75] \right)$ and & Flag 0\\
$\rm \left([M/H]\in [-3.0, 0.75]~dex \right)$ and & (62.354\%) \\
$\rm \left|[\alpha/Fe]-[\alpha/Fe]_{MW}\right|\leq 0.35~dex$ & \\
        &        \\
\hline
    \end{tabular}
    \tablefoot{The value $\rm [\alpha/Fe]_{MW}$ refers to the trend in \alphafe\ vs. \met\ observed for Milky Way stars, and expected from its chemical evolution \citep[e.g.][]{McWilliam97, Palicio23b}. It can be approximated by the piecewise function $\rm [\alpha/Fe]_{MW}=0.4$~dex if \met$<$-1~dex, $\rm [\alpha/Fe]_{MW}=0$~dex if \met$>$0~dex, and the linear relation $\rm -0.4\times[M/H]$ that connects the two extremes. }
    \label{tab_cond_extrapol}
\end{table}
\begin{table}[!h]
    \centering
    \caption{Conditions for the different values of \texttt{Mflag}.}
    \begin{tabular}{|c|c|c|}
    \hline
    Condition & Value & \%\\
    \hline
    $Flux_{\max}$ cannot be computed  & 9 & 0\\
    $Flux_{\max} \geq 1.6$ & 3 & 11\\
    $1.4 \leq Flux_{\max} < 1.6$ & 2 & 27\\
    $1.2 \leq Flux_{\max} < 1.4$ & 1 & 33\\
    $Flux_{\max} < 1.2$ & 0 & 29\\
    \hline
    \end{tabular}
    \label{tab_cond_Mflag}
\end{table}
\begin{table}[!h]
    \centering
    \caption{Conditions for the different values of \texttt{loggCalibFlag}.}
    \begin{tabular}{|c|c|c|}
    \hline
    Calibration & Value & \%\\
    \hline
    Asteroseismology ($D\geq7.13$)  & 4 & 10.46\\
    Asteroseismology ($5.13\leq D<7.13$)& 3 & 8.02\\
    Asteroseismology ($D<5.13$) & 2 & 14.12\\
    Astrometric $\log g$ calibration & 1 & 66.03\\
    Polynomial & 0 & 1.38 \\
    \hline
    \end{tabular}
    \label{tab_cond_calibflag}
    \tablefoot{See Appendix \ref{Sect_App_Mahalanobis} for the definition of the Mahalanobis distance. }
\end{table}
\begin{table}
    \centering
    \caption{Coefficients $C_n$ required for the computation of the \texttt{XUpLim} and \texttt{XUncer} \textnothing{flags} associated with the abundances of the newly included chemical elements. }
    \begin{tabular}{|c|cccccccc|}
    \hline
    Elt. & $C_1$ & $C_2$ & $C_3$ & $C_4$ & $C_5$ & $C_6$ & $C_7$ &  $C_8$ \\
     & (K) & (K) &  &  &  &  &  &  (dex) \\
    \hline
    Na & 5500 & 9000 & -1 & 5.5 & 2.0& 500 & -3.5 & 99\\
    Al & 5500 & 9000 & -1 & 5.5 & 2 & 100 & -3.5 & 99\\
    P & 5500 & 9000 & -1 & 5.5 & 2 & 100 & -3.5 & 99\\
    Cl & 5500 & 9000 & -1 & 5.5 & 2 & 100 & -3.5 & 99\\
    K & 3500 & 5500 & -1 & 5.5 & 2 & 100 & -3.5 & 99\\
    Sr & 5500 & 9000 & -1 & 5.5 & 5 & 100 & -3.5 & 99\\
    Sm & 3500 & 5500 & -1 & 5.5 & 5 & 100 & -3.5 & 99\\
    Hf & 3500 & 5500 &-1 & 5.5 & 2 & 100 & -3.5 & 99\\
    \hline
    \end{tabular}
    \tablefoot{Elements analysed for \gaia\ DR3 preserve their values from Table C.11 in \citet{GSPSpecDR3}. }
    \label{tab_coeffs_xuplim_xuncer}
\end{table}
\begin{figure}
    \centering
    \includegraphics[width=0.40\textwidth]{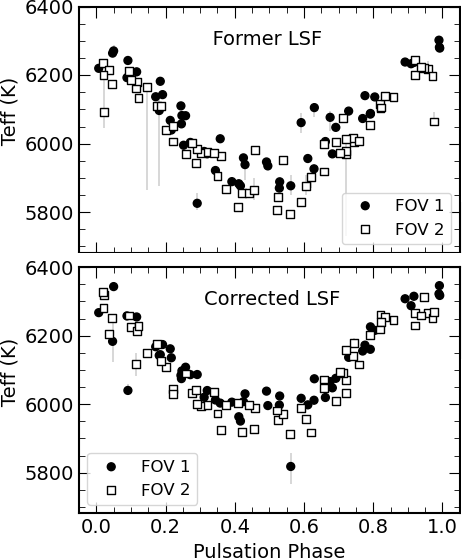}
    \caption{Dependence of the epoch estimations of \teff\ on the field of view for the classical Cepheid DT Cyg. The top (bottom) panel refer to the \gaia\ DR3 (DR4) models for the LSF. Parameters derived from epoch spectra collected in the first (second) FoV are denoted by solid circles (open squares).}
    \label{Fig_FOV_dependence}
\end{figure}
\begin{figure}
    \centering
    \includegraphics[width=0.99\linewidth]{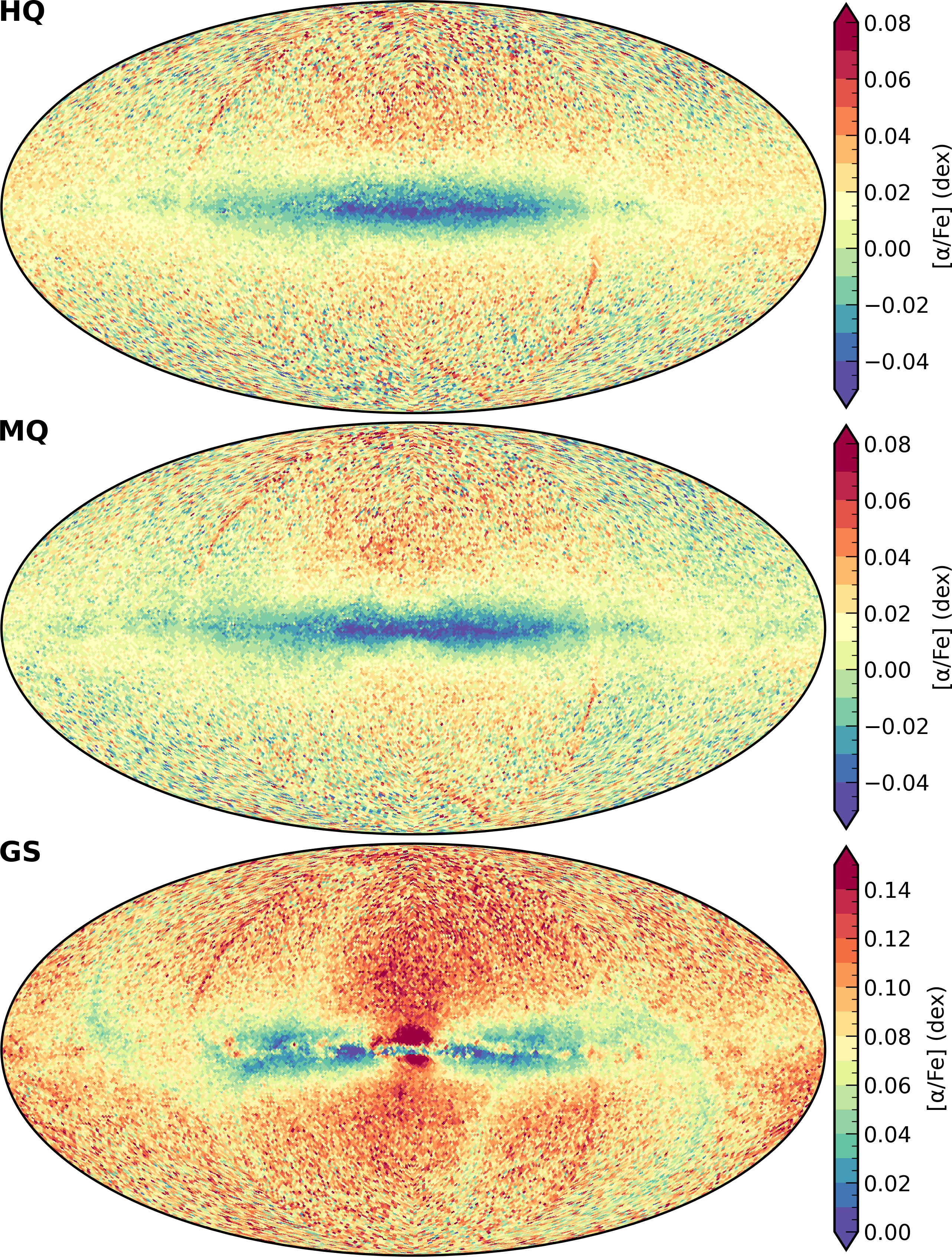}
    \caption{Same as Fig. \ref{Fig_all_sky_gspspec_met} but for \alphafe. }
    \label{Fig_all_sky_gspspec_alpha}
\end{figure}
\end{appendix}
\end{document}